\documentclass{aa}

\usepackage{graphicx}

\usepackage{txfonts}

\usepackage{natbib} 
\bibpunct{(}{)}{;}{a}{}{,} 

\usepackage{amsmath,amssymb}

\usepackage{hyperref}  

\hypersetup{colorlinks=true,linkcolor=blue,citecolor=blue,filecolor=blue,urlcolor=blue}

\usepackage{tikz}
\usetikzlibrary{shapes, arrows.meta, positioning, calc} 

\usepackage{verbatim}

\usepackage{listings}
\usepackage{xcolor} 

\begin{document}

\tikzset{
        block/.style={
                draw,
                fill=cyan!30,
                rectangle,
                minimum height=3em,
                minimum width=6em,
                align=center,
                rounded corners
        },
        coordinate node/.style={
                coordinate 
        },
}

   \title{The Age Machine: A tool for estimating asteroseismically calibrated stellar ages for \textit{Gaia} DR3 main-sequence stars} 

   \subtitle{A data-driven machine learning approach}
  \author{G. Valle \inst{1, 2}, M. Dell'Omodarme \inst{1}, P.G. Prada Moroni
        \inst{1,2}, S. Degl'Innocenti \inst{1,2} 
}
\titlerunning{Age Machine}
\authorrunning{Valle, G. et al.}

\institute{
        Dipartimento di Fisica "Enrico Fermi'',
        Universit\`a di Pisa, Largo Pontecorvo 3, I-56127, Pisa, Italy
        \and
        INFN,
        Sezione di Pisa, Largo Pontecorvo 3, I-56127, Pisa, Italy
}


   \date{Received ; accepted }

  \abstract
{}
{
We aim to calibrate a data-driven machine learning approach for main-sequence (MS) and subgiant-branch (SGB) stars that provides asteroseismic-quality ages using extinction-corrected \textit{Gaia} absolute magnitudes and \textit{Gaia} metallicity estimates.
}
{
Using the APOKASC catalogue data for MS and SGB stars, we compared stellar masses and ages derived from global asteroseismic data supplemented by Apache Point Observatory Galaxy Evolution Experiment (APOGEE) spectroscopy, against those from \textit{Gaia} DR3 absolute magnitudes combined with APOGEE metallicities. The stellar parameters were estimated using the Stellar CharactEristics Pisa Estimation gRid (SCEPtER) pipeline, coupled with stellar models whose abundance mixtures follow the empirical element-by-element trends with [$\alpha$/Fe]. To reconcile the results from the different input sets, we developed the Age Machine, a hierarchical Bayesian model.  The predictor is trained on \textit{Gaia} magnitudes and GSP-Phot metallicities [M/H] using stellar-model ages inferred with SCEPtER from seismic observables as training targets. For each new star, a generalized additive model (GAM) provides the predicted age, while a generalized linear model (GLM) captures the uncertainty of the reference-age scale; combined with the propagation of observational uncertainties, these components define the central 68\% predictive interval.
}
{
Our asteroseismic estimates for MS stars show excellent agreement with literature values (median differences of 0.7\% in mass and 1.9\% in age), whereas significant discrepancies emerge for SGB stars. Furthermore, fitting \textit{Gaia} DR3 absolute magnitudes and APOGEE DR17 chemical constraints directly with SCEPtER yields systematic mass overestimations in MS, leading to age underestimations ranging from 2 Gyr at the turn-off to 4 Gyr for less evolved stars. The Age Machine successfully mitigates these biases. Validated through a leave-one-out procedure, it achieves a median relative predictive uncertainty of 22.6\%, closely mirroring the 20.8\% intrinsic uncertainty in reference ages, and a minimal relative bias of 0.8\%, enabling accurate star-by-star age estimates for large-scale surveys. Future observations from the PLATO mission will provide ideal benchmark targets to further refine and validate the Age Machine.
}
{} 

   \maketitle

\section{Introduction}\label{sec:intro}

Unlike fundamental stellar parameters such as mass or radius, stellar age is not a directly measurable quantity but must be inferred by comparison with theoretical stellar evolution models. The most common technique, colour-magnitude diagram isochrone fitting  \citep[e.g.][]{Pont2004, Jorgensen2005}, yields reasonable accuracy for stars on the main-sequence (MS) near the turn-off region. For red giant branch (RGB) stars, however, this method is prone to non-negligible statistical and systematic errors \citep[see, e.g.][]{Soderblom2010, Sanders2018}, because different ages can map to similar observable parameters. 
Another precise and robust method for stellar age estimation is based on asteroseismology. Thanks to high-quality datasets from satellite missions like \emph{Kepler} and the Transiting Exoplanet Survey Satellite (TESS; \citealt{Borucki2010, Ricker2015}), asteroseismic ages have been successfully derived for large samples of RGB stars, enabling relevant advances in Galactic archaeology \citep[e.g.][]{Miglio2012, Pinsonneault2018, Warfield2024, Valle2024age}. However, despite its superior accuracy, the determination of the necessary asteroseismic parameters is observationally resource-intensive and complex, requiring high-quality, long-duration, and continuous photometric time series.

Alternative approaches to stellar age estimation involve using precise chemical abundances to determine approximate stellar ages, often referred to as chemical clocks. For example, the [C/N] ratio in RGB stars has been successfully used to predict population ages \citep{Salaris2015}.
A distinct example for solar twins is the empirical correlation between [Y/Mg] and stellar age \citep{Nissen2015}. All these abundance-age relations provide empirical age proxies within their calibration domain.
Building on this, the last decade has seen several efforts to link derived stellar ages to various stellar characteristics using machine learning models. These studies attempt to create fast, scalable age predictors by training on small samples with high-quality ages. For example, \citet{Anders2023b} trained an eXtreme Gradient Boosting \citep[XGBoost;][]{Chen2016} model using asteroseismic ages for red giants observed by  Apache Point Observatory Galactic Evolution Experiment (APOGEE) and \emph{Kepler}. Similarly, \citet{Boulet2024} adopted CatBoost \citep{Prokhorenkova2018} over \emph{Kepler} and TESS stars. Other works have focused on using chemical abundances alone, such as \citet{Hayden2022}, who used MS turn-off stars with isochrone-fitting ages as their training set, and \citet{Wu2018}, who developed a method based on Kernel principal component analysis  \citep[e.g.][]{Scholkopf1998} to estimate ages and masses from Large Sky Area Multi-Object Fiber Spectroscopic Telescope (LAMOST) spectra, subsequently modelling the age as a function of effective temperature, $\log g$, [Fe/H], [$\alpha$/Fe], [C/N], and [C/Fe] using polynomial regression.  \citet{StoneMartinez2025} used a normalizing-flow model based on APOGEE abundances, surface gravity, and effective temperature to predict ages calibrated to asteroseismic estimates.

The availability of independent constraints provides useful tests of seismic inference. Eclipsing red-giant binaries test asteroseismic scaling relations \citep{Gaulme2016}; comparisons of seismic radii and distances with \textit{Gaia} parallaxes test the radius scale over broad evolutionary ranges \citep{Huber2017}; and cluster analyses provide common-age tests of seismic and evolutionary modelling \citep[e.g.][]{Brogaard2023}. Although these comparisons strengthen the empirical assessment of the seismic inference, they do not turn the  stellar-model ages into model-independent ground truth.

A complementary and highly scalable possibility to infer stellar parameters comes from the unprecedented high-precision photometry and astrometry provided by the \textit{Gaia} mission \citep{Gaia2021}. The \textit{Gaia} astrophysical parameter inference system  \citep[Apsis;][]{Bailer2013} provided stellar parameters for about 470 million sources, using low-resolution spectra in the $BP$ and $RP$ bands combined with photometry and astrometry. Crucially, however, the validation of these parameters has revealed significant systematic uncertainties, suggesting care when adopting Apsis estimates for individual stars \citep{Brandner2023b}. 

Clearly, the vastness of the \textit{Gaia} dataset remains an unparalleled resource, and recent literature reports several efforts to use \textit{Gaia} data for stellar age estimation \citep[e.g.][]{Ciuca2021, Casamiquela2024, Sagear2024, Almannaei2026}.
Although highly precise asteroseismic stellar ages exist for only thousands of stars, the \textit{Gaia} dataset spans a range several orders of magnitude larger. Obtaining asteroseismic-equivalent stellar ages from this dataset and providing a robust and reliable determination of their confidence intervals for individual stars would constitute a major advancement for Galactic archaeology.

This paper is the first in a series devoted to transferring an asteroseismically anchored stellar-model age scale to large photometric samples, using statistical methods adapted to different evolutionary phases. The present work establishes the calibration for MS stars; SGB stars are retained in the grid-based comparison as a diagnostic evolutionary regime but are not used to train the final model. Our goal is twofold.
First, we will quantify the differences and systematic biases in age estimates derived from asteroseismic data versus those obtained from isochrone-based parameters using \textit{Gaia} photometry over the same stellar sample. 
To isolate the impact of observational constraints, we employ an identical estimation method and the same underlying stellar models for both approaches. This eliminates model-dependent variability, ensuring that our results represent the baseline, unavoidable bias inherent in using different input data.
This is an essential step, as a major problem in the current literature is the non-homogeneous and inconsistent age estimates resulting from different model grids and input physics adopted by distinct research groups.
Second, we present the Age Machine\footnote{\url{https://astro.df.unipi.it/stellar-models/agemachine/}}, a statistical model designed to estimate asteroseismically calibrated stellar ages from extinction-corrected \textit{Gaia} absolute magnitudes and \textit{Gaia} metallicity estimates. This model enables age determination for the vast population of stars in the \textit{Gaia} catalogue that lack measured asteroseismic global parameters. This approach is especially relevant for the MS phase; unlike evolved stars, the detection of precise asteroseismic parameters for MS stars is typically restricted to nearby bright targets due to their low oscillation amplitudes and high signal-to-noise requirements \citep[see, e.g.][]{Chaplin2011}.
Extreme care is taken in modelling the predictive intervals for individual stars, separately from the scatter of the point-prediction residuals (see, e.g. \citealt{Ciuca2021, Almannaei2026} for discussions about the risk of underestimating prediction uncertainties and \citealt{StoneMartinez2025} for approaches to represent the posterior predictive distribution).
A planned extension will address RGB stars separately. Their different evolutionary properties require a dedicated statistical treatment, rather than a direct application of the MS calibration developed here. The ultimate outcome of these works is a first step towards developing a chrono-chemo-kinematical map of the Galaxy based on an homogeneous age scale anchored to the robust and reliable asteroseismic one. 
Such a map would be fundamental in addressing open problems concerning Galaxy assembly and evolution.

The analysis is organized in two explicitly separated stages. First, Stellar CharactEristics Pisa Estimation gRid (SCEPtER) \citep{scepter1,eta} is used with a common evolutionary grid to infer stellar parameters under alternative sets of observational constraint. Second, the SCEPtER ages, inferred from global seismic observables together with APOGEE Data Release (DR)17 atmospheric constraints, are used as the stellar-model age labels for training and validating the Age Machine. Sect.~\ref{sec:method} defines the data, stellar models, SCEPtER inference, and statistical framework; Sect.~\ref{sec:results} compares the grid-based estimates obtained under different observational constraints; Sect.~\ref{sec:agemachine} develops and validates the Age Machine; and Sect.~\ref{sec:conclusions} summarizes the applications, limitations, and conclusions.

\section{Methods}\label{sec:method}

This section separates the ingredients of the two stages of the analysis. Sects.~2.1--2.3 describe the observational data, the stellar-model grid, and the SCEPtER grid-based inference used to compare alternative observational constraints. Section~\ref{sec:statmod} introduces the statistical framework of the Age Machine. For the statistical analysis, we considered \textit{Gaia} DR3 [M/H] estimates from both General Stellar Parametrizer from Photometry (GSP-Phot) and Generalized Stellar Parametrizer-Spectroscopy (GSP-Spec). The GSP-Phot metallicity is adopted in the baseline Age Machine model, whereas GSP-Spec [M/H] is used only in an alternative predictor tested for comparison in Sect.~\ref{sec:agemachine}. These \textit{Gaia} metallicity estimates are distinct from the APOGEE DR17 [Fe/H] and [$\alpha$/Fe] abundances adopted in the SCEPtER photometric fit. The training labels, their uncertainties, the predictors, and the validation strategy are explicitly specified in Sect.~\ref{sec:agemachine}.

\subsection{Data selection}

The APOKASC catalogue presented in \citet{Serenelli2017} contains spectroscopic and asteroseismic data for 415 MS and SGB stars.
Asteroseismic data have been obtained by the \emph{Kepler} mission \citep{Borucki2010}, while spectroscopic parameters have been obtained by APOGEE DR13 \citep[APOGEE DR13;][]{Albareti2017}. The catalogue contains mass, radius, and age estimates obtained by grid-based modelling, using twelve different pipelines. The estimates were obtained using both global asteroseismic parameters, $\Delta \nu$ and $\nu_{\rm max}$, and atmospheric parameters, $T_{\rm eff}$ and [M/H]. 

We updated the atmospheric data matching the stars to the APOGEE DR17 catalogue \citep{Abdurrouf2022}. A major difference between these two datasets is that a significant trend of effective temperature with metallicity, present in the DR13 release, was corrected in DR17. This change is potentially important because, as already discussed by   \citet{Serenelli2017}, a change in the effective temperature scale significantly affects the stellar parameter estimates. Moreover, \citet{Valle2018} showed that the uncertainty in effective temperature is the main source of variability for asteroseismic age estimates in the MS.  
After removing stars with unreliable or missing determinations of [Fe/H], $T_{\rm eff}$, or [$\alpha$/Fe], 401 stars remained in the sample.

\begin{figure}
        \centering
        \resizebox{\hsize}{!}{\includegraphics{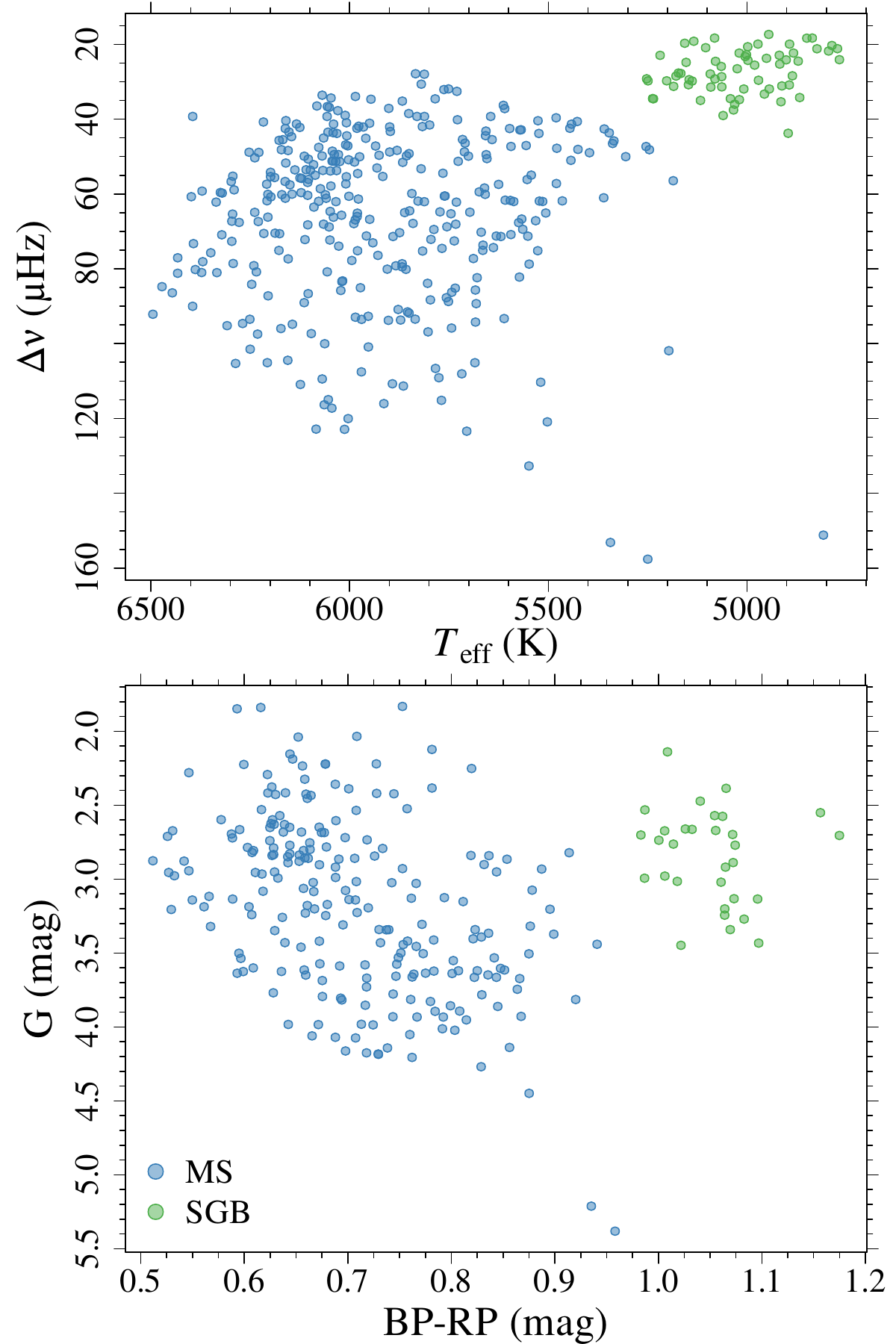}}
        \caption{Datasets selected for the analyses. {\it Top}: Sample of 401 stars for asteroseismic analysis in the $\Delta \nu$ -- $T_{\rm eff}$ plane, divided according to the evolutionary phase. {\it Bottom}: Sample of 255 stars for the photometric analysis in the absolute $G$ vs $BP-RP$ plane.    }
        \label{fig:cmd}
\end{figure}

These objects were cross-matched\footnote{Cross-matching was performed with the Mikulski Archive for Space Telescopes (MAST) online tools.} to the \textit{Gaia} DR3 catalog \citep[DR3;][]{Gaia2021} to obtain $G$, $BP$, and $RP$ magnitudes, coordinates ,and parallax. The parallax was corrected according to the \textit{Gaia} zero-point  \citep{Lindegren2021}. For context, independent seismic investigations of \textit{Gaia} EDR3 parallax systematics using red giants observed by {\emph{Kepler}}, Kepler-K2, and TESS provide complementary tests of zero-point correction and its residual trends \citep{Khan2023a,Khan2023b}. Distances were obtained using the inverse parallax, which is appropriate given the fact that the maximum relative error is about 4\% \citep{Bailer2021, Fouesneau2023}.
To estimate the absolute magnitudes $M_G$, $M_{BP}$ and $M_{RP}$ in the \textit{Gaia} bands, the extinction $A_0$ was obtained from the 3D dust maps of \citet{Lallement2022}.
Extinctions in the broad \textit{Gaia} bands were computed from the \citet{Danielski2018} relations, using $A_0$ extinction, effective temperature, and log gravity. For the present sample, the effective temperature and surface gravity entering these extinction coefficients were taken from the atmospheric-parameter set associated with the APOGEE DR17 cross-match. Thus, the expression '\textit{Gaia}-only' used below refers to the final predictor vector, not to every pre-processing step: a user starting from apparent \textit{Gaia} photometry must first supply extinction-corrected absolute magnitudes, obtained with the distance and extinction corrections described here or with an equivalent procedure. Errors in absolute magnitudes were obtained by propagating the uncertainty in distance, $A_0$, and in the apparent magnitudes. The median error in the absolute  magnitudes was about 0.008 mag. 
Objects with $\texttt{RUWE} > 1.4$, missing magnitude determinations, or \texttt{non\_single\_star} flag set were removed from the sample. This final photometric dataset contains 255 stars. 
The \textit{Gaia} photometric dataset was supplemented with chemical information from the \textit{Gaia} DR3 catalogue. The \textit{Gaia} chemical quantities used in statistical-model comparisons are [M/H] estimates from GSP-Phot and GSP-Spec \citep{Andrae2023,RecioBlanco2023}. 
The analysed asteroseismic and photometric samples are shown in Fig.~\ref{fig:cmd} divided according to the evolutionary stages of MS or SGB.

\subsection{Stellar models grid}

We use the stellar-evolution grid described in \citet{Valle2024age}. It was calculated for the mass range 0.8 to 1.9 $M_{\sun}$, from the pre-main sequence to the tip of the RGB.
The initial metallicity [Fe/H] ranged from $-1.5$ dex to 0.4 dex with
a step of 0.025 dex. 
We adopted the solar heavy-element mixture of \citet{AGSS09}. 
The initial helium abundance was determined from the commonly used linear relation $Y = Y_p+\frac{\Delta Y}{\Delta Z} Z$
with the primordial helium abundance  $Y_p = 0.2471$ from \citet{Planck2020} and $\Delta Y/\Delta Z = 2.0$. Microscopic diffusion was considered according to \citet{thoul94}.
 The distinctive characteristic of the adopted stellar models is that $\alpha$ enhancement for different elements follows the empirical scaling with $[\alpha/{\rm Fe}]$ determined in \citet{Valle2024cno}. Stellar models were computed for $[\alpha/{\rm Fe}]$ from $-0.1$ to 0.4 with a step of 0.1 dex. 
Further details of the physics implemented in the stellar model computations are available in \citet{Valle2024age}.

Raw stellar evolutionary tracks were reduced to a set of tracks with the same number of homologous points according to the evolutionary phase.
Details about the reduction procedure are reported in the appendix of \citet{incertezze1}. Only models younger than 14 Gyr were retained in the fitting grid. 
The bolometric corrections used to derive the \textit{Gaia} magnitudes were obtained from the PHOENIX2011 grid \citep{Allard2011}, which encompasses the effective temperatures from $400\,\mathrm{K}$ to $100\,000\,\mathrm{K}$ and surface gravities between $-0.5$ and $5.5$ dex.

\subsection{Fitting technique}\label{sec:fit-method}

The analysis was carried out using the SCEPtER pipeline\footnote{Publicly available on CRAN: \url{http://CRAN.R-project.org/package=SCEPtER}.}, a well-tested technique to fit single and binary systems
\citep[e.g.][]{scepter1,eta}. 
The pipeline estimates  the parameters of interest (i.e. the stellar mass, radius, and age), adopting a grid-based maximum-likelihood approach.

Here, we provide only a sketch of the method for convenience. For every
star, a fitting grid with [$\alpha$/Fe] equal to the observed values is
obtained by means of linear interpolation over the pre-computed stellar model grids. Then for every $j$-th point in the fitting grid, a likelihood estimate is obtained as
\begin{equation}
        {{\cal L}}_j = \left( \prod_{i=1}^n \frac{1}{\sqrt{2 \pi}
                \sigma_i} \right) 
        \times \exp \left( -\frac{\chi^2}{2} \right)
        \label{eq:lik}
        ,\end{equation}
\begin{equation}
        \chi^2 = \sum_{i=1}^n \left( \frac{o_i -
                g_i^j}{\sigma_i} \right)^2
        \label{eq:chi2},
\end{equation}
where $o_i$ are the $n$ observational constraints, $g_i^j$ are the $j$-th grid point corresponding values, while $\sigma_i$ represents the observational uncertainties. 
The estimated stellar parameters were obtained by a weighted mean over the grid points, where each model’s weight reflects its likelihood. The confidence interval for these estimates was obtained by means of a Monte Carlo simulation, repeating the estimation $n = 1000$ times for every
star. These synthetic stars were obtained by means of Gaussian perturbations around their observed values, adopting a diagonal covariance matrix. The median of the $n$ ages was
taken as the best estimate of the true values; the 16th and 84th
percentiles of the $n$ values were adopted as a $1 \sigma$ confidence interval.

The computation was repeated assuming different sets of observational constraints. Scenario A adopts asteroseismic global parameters $\Delta \nu$ and $\nu_{\rm max}$ from \citet{Serenelli2017} and atmospheric parameters $T_{\rm eff}$, [Fe/H], and [$\alpha$/Fe] from APOGEE DR17. Scenario B serves as a comparison with \citet{Serenelli2017} and adopts asteroseismic and atmospheric constraints from \citet{Serenelli2017}. For both scenarios we adopted the conservative estimates of 100 K as the error in effective temperature determinations, and 0.1 dex in [Fe/H]. This error was set considering the variability between different determinations discussed in the literature \citep[see e.g.][]{Ramirez2005, Schmidt2016, Yu2023, Hegedus2023}. For both scenarios A and B the values of $\Delta \nu$ in the fitting grid are obtained from the scaling relations. The fit values have been corrected according to the prescription \citet{Sharma2016} using the \texttt{asfgrid} software \citep{Stello2022}. For computational efficiency, the corrections were applied to the observational data and not to the stellar model grids \citep{Pinsonneault2018, Stasik2024}.
However, this correction has a negligible impact on the results, as we directly verified by repeating the estimations without it. The mean variations in the estimated stellar parameters were about 0.1\% (MS) and 0.6\% (SGB) for mass, and 0.7\% (MS) and 1.6\% (SGB) for age, values significantly lower than the precision in the estimated parameters.

Scenario C uses as constraints only absolute \textit{Gaia} magnitudes, [Fe/H] and [$\alpha$/Fe] from APOGEE DR17. Thus, the masses and ages referred to below as scenario C or \textit{Gaia}-photometric estimates are parameters inferred by SCEPtER from \textit{Gaia} DR3 absolute magnitudes and APOGEE chemical constraints, not parameters supplied directly by \textit{Gaia}.

\subsection{Statistical framework of the Age Machine}\label{sec:statmod}

We denote the physical stellar age by $\tau$ and its transformed regression response by $y=\ln[\tau/(14\,\mathrm{Gyr}-\tau)]$, with $\tau$ expressed in Gyr. The baseline predictors are $\mathbf{x}=(G,BP,RP,\mathrm{[M/H]})$, where [M/H] is the \textit{Gaia} DR3 GSP-Phot estimate and $G$, $BP$, $RP$ are absolute \textit{Gaia} magnitudes. The physical age labels $\tau$ and their uncertainties $\sigma_{\tau}$ are the scenario A SCEPtER stellar-model ages inferred from the global seismic observables and APOGEE DR17 atmospheric constraints described in Sect.~\ref{sec:fit-method}; the transformed response uncertainty is denoted $\sigma_y$.
We adopt a semi-parametric regression approach based on generalized additive models (GAMs; \citealt{Hastie1986, Wood2017}).  
The possible inclusion of other predictors in the model was evaluated as explained in Appendix~\ref{sec:app}. 

The GAMs represent a flexible extension of generalized linear models by replacing rigid linear predictors with non-parametric smooth functions of the covariates. This approach allows the response variable $y$ to depend on unknown functional forms of $\mathbf{x}$ that are determined by the data rather than being predefined. The general structure of the model is expressed as
\begin{equation}
        g(\mu_i) = A_i \theta + \sum_j f_j(S_j(x)) 
,\end{equation}
where $g(.)$ is the link function and $\mu_i  = \mathbb{E}(y_i)$ represents the expected value of the response. Here, $y_i$ is assumed to follow a distribution from the exponential family defined by the mean $\mu_i$ and a scale parameter $\phi$. The term $A_i \theta$ captures the parametric components of the model, while $f_j$ denotes the smooth functions applied to specific subsets $S_j$ of the predictors.
The smoothing functions $f_j(.)$ are then expanded on a basis of functions, which are completely known. If $b_j(x)$ is the $j$-th such basis function, then $f(.)$ is
assumed to have a representation
\begin{equation}
        f(x) = \sum_{j=1}^k b_j(x) \; \beta_j.
\end{equation}
In this formulation, $\beta_j$ are the unknown coefficients and $k$ represents the dimension of the basis space, which constrains the potential complexity of the fit. We estimated these functions using penalized regression methods, where the optimal balance between flexibility and smoothness was automatically determined using the generalized cross-validation criterion \citep{Wood2017}.
The computations were carried out in R 4.5.2 \citep{R}, relying on the \texttt{gam} function implemented in the \texttt{mgcv} library.  This function employs penalized regression splines with basis functions optimized for the chosen number of basis functions \citep{Wood2017}.
Finally, the sufficiency of the basis dimensions was evaluated using the $k'$ diagnostic test to ensure the smooths adequately captured the underlying data trends \citep{Wood2017}.

We adopted a Bayesian hierarchical framework that 
accounts for: (i) heterogeneous heteroscedastic uncertainties in the training 
sample; (ii) observational noise in the predictors when producing predictions 
for new objects; and (iii) uncertainty in the model coefficients, propagated 
via Markov chain Monte Carlo (MCMC) sampling.
Posterior predictive distributions are derived by combining all uncertainty 
sources and summarized through the posterior mean and the central 68\% predictive interval. Details about the adopted models and their validations are in Appendixes~\ref{sec:app} and \ref{sec:apptest}. The full model is publicly available to users\footnote{\url{https://astro.df.unipi.it/stellar-models/agemachine/}}, and details on its usage can be found in Appendix~\ref{sec:appweb}. 

Although the model predictors are subject to observational errors, these were  omitted in the regression framework. This simplification is justified by the fact that the measurement uncertainties associated with absolute \textit{Gaia} magnitudes are several orders of magnitude smaller than the observed sample variance of the variable. Consequently, the reliability ratio is near-unity, ensuring that any bias introduced by ignoring measurement uncertainty is negligible and well within the margins of the model's standard errors.
Regarding metallicity [M/H], although its associated uncertainty is inherently larger than that of the photometric data, it was also excluded from the final fit. Given that the observed variance of [M/H] in our sample significantly dominates the individual measurement errors, the impact on the stability of the coefficients is not expected to be significant.
However, to test this simplification, we implemented a full Bayesian errors-in-variables model that explicitly accounts for predictor uncertainty\footnote{The model was implemented using the R library \texttt{brms} \citep{brms}, which compiles user-defined models into Stan code \citep{Carpenter2017}. Estimation was carried out using MCMC sampling to ensure accurate quantification of uncertainty. }. This approach yielded inferior predictive performance on unseen data and required a hundredfold increase in computational cost; consequently, the simpler model was retained for the final analysis.

\section{Comparison of SCEPtER mass and age estimates}\label{sec:results}

This section assesses how the SCEPtER-inferred masses and ages depend on the adopted observational constraints while holding the estimation framework and stellar-model grid fixed. Scenarios A, B, and C therefore isolate the effect of changing the constraint set rather than the inference machinery. These comparisons also motivate the transfer developed in Sect.~\ref{sec:agemachine}: the scenario A seismic SCEPtER ages define the stellar-model reference scale used as the Age Machine training labels, whereas \textit{Gaia} observables provide the predictors used to transfer that scale to stars without measured seismic parameters.

\subsection{Mass estimates}

\begin{figure*}
        \centering
        \includegraphics[width=18.4cm,angle=0]{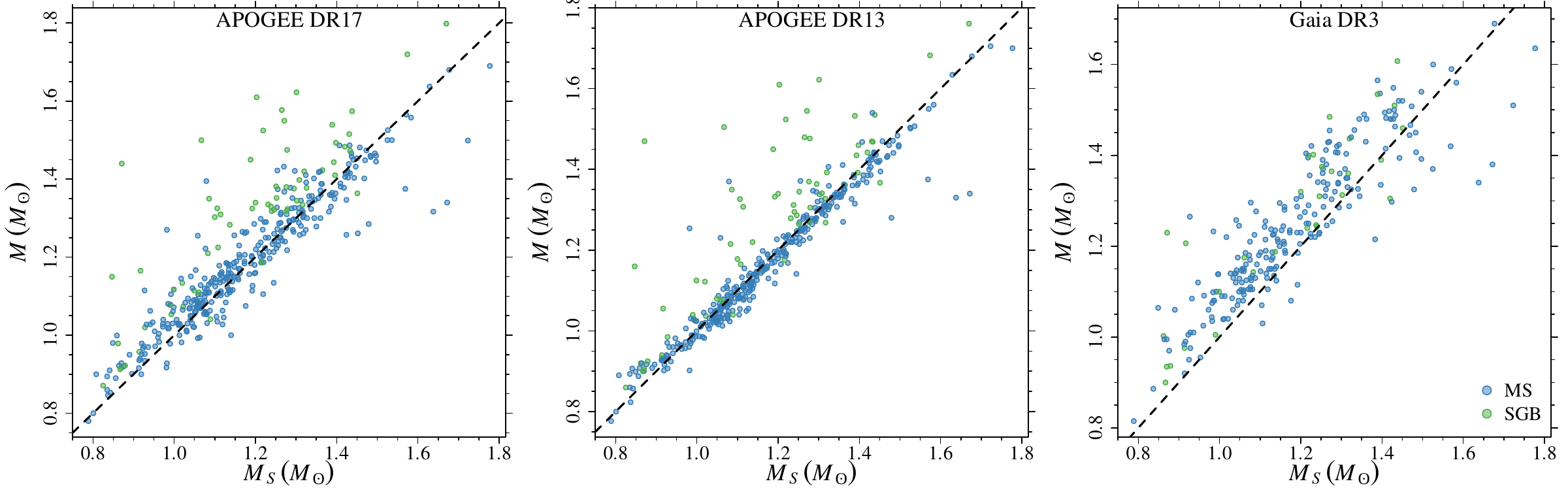}
        \caption{Scatter plot of masses $M$ estimated in this work under different scenarios and the $M_S$ from \citet{Serenelli2017}. {\it Left}: Scenario A, which adopts APOGEE DR17 constraints. Blue circles identify MS stars, while green ones correspond to SGB stars. {\it Middle}: Same but for scenario B, which adopts APOGEE DR13 constraints. {\it Right}: Same as the left panel but for scenario C which adopts \textit{Gaia} absolute $G$, $BP$, and $RP$ magnitudes and metallicity from APOGEE DR17 in the fit. The scenario C masses are SCEPtER inferences from these constraints and are not masses supplied by \textit{Gaia}. }
        \label{fig:mass}
\end{figure*}

As expected, the results of scenario B show the best agreement with those of \citet{Serenelli2017}. This is because the observational constraints are identical, leaving the adopted stellar models as the only difference. Overall, the agreement with \citet{Serenelli2017} in both scenarios A and B is remarkable for MS stars but becomes progressively worse for SGB (see Fig.~\ref{fig:mass}). When adopting APOGEE DR17 constraints (scenario A), the median relative difference between our estimated masses ($M$) and those provided by \citet{Serenelli2017} ($M_S$) is 0.9\% in the MS, while our results show an overestimation of approximately 7.8\% in the SGB. The median absolute deviation (MAD) between these estimates is 3.9\% in the MS and 5.5\% in the SGB. When adopting APOGEE DR13 constraints (scenario B), the MS differences are reduced even further: the median relative differences are $-0.7\%$ in the MS and 5.3\% in the SGB. Furthermore, the MS MAD is reduced to 1.7\%, although it remains at 5.5\% in the SGB. These discrepancies are consistent with the analysis by \citet{Serenelli2017}, which reported an average difference of about 3.5\% between different mass-estimation pipelines. 

\begin{figure}
        \centering
        \resizebox{\hsize}{!}{\includegraphics{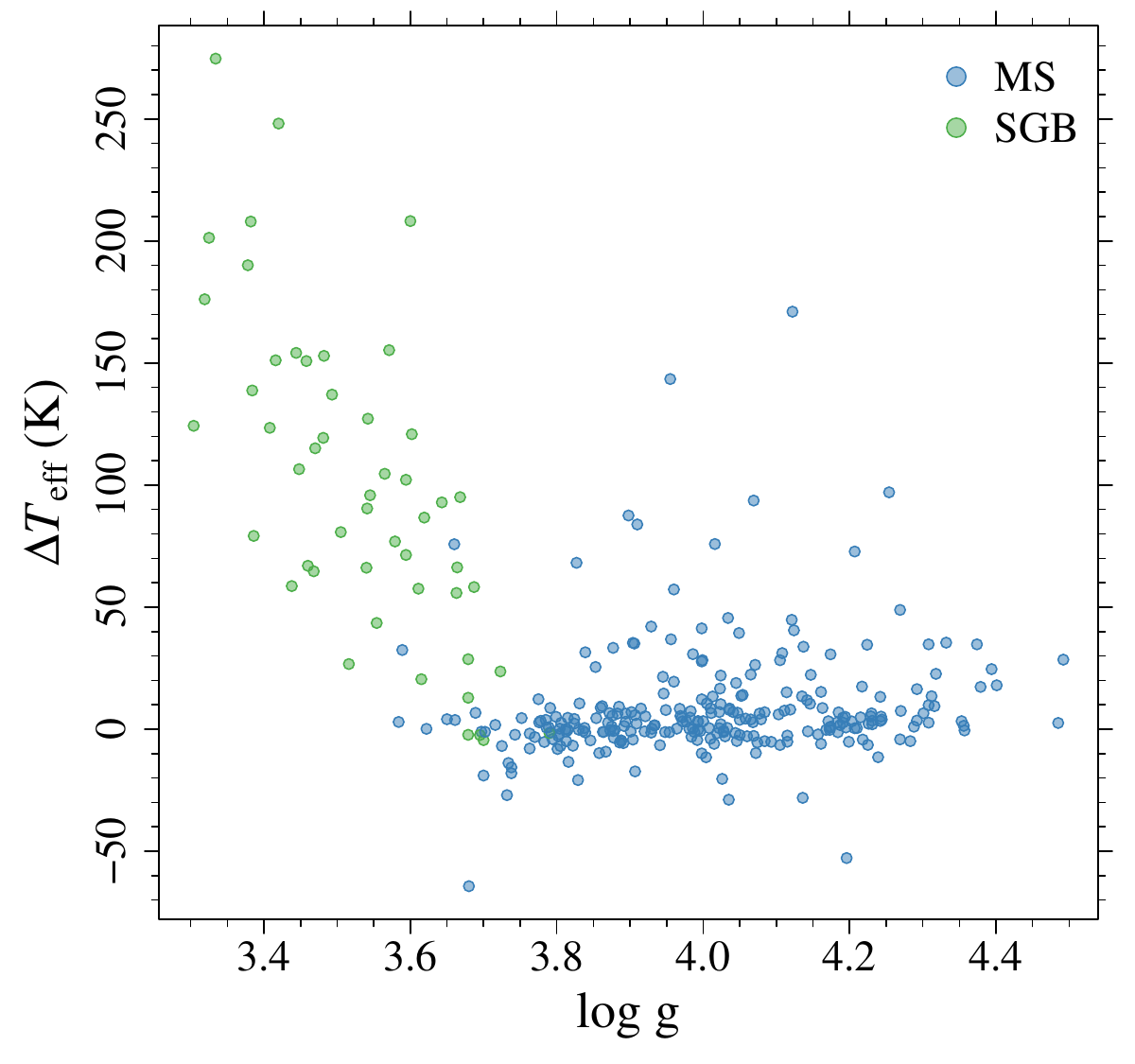}}
        \caption{Discrepancies between  fitted and observed effective temperatures as a function of $\log g$ for scenario B. The colour coding is the same as in Fig.~\ref{fig:cmd}.  }
        \label{fig:teff}
\end{figure}

The discrepancy between our estimates and those of \citet{Serenelli2017} increases as $\log g$ decreases. As models approach the RGB, the impact of discrepancies in the effective temperature scale between models and observations becomes increasingly significant. This is illustrated in Fig.~\ref{fig:teff} (scenario B), where the differences between the effective temperatures fitted and observed are plotted against $\log g$. These discrepancies -- extensively investigated by \citet{Valle2024age} for RGB stars -- bias mass estimations. The magnitude of this bias is model-dependent; differing input physics may result in systematic shifts. In fact, a similar trend is reported in Fig.~8 of \citet{Serenelli2017} when comparing various models. Given these results, relying on estimated stellar parameters for SGB stars is potentially problematic. A possible solution, frequently adopted for RGB stars, is to ignore the $T_{\rm eff}$ constraint in the asteroseismic fit and instead rely on masses derived from scaling relations \citep[e.g.][]{Martig2015, Warfield2021, Warfield2024, Valle2024age}.

The results of scenario C, which employs \textit{Gaia} absolute magnitudes alongside [Fe/H] and [$\alpha$/Fe] from APOGEE DR17 as constraints, present a distinct behaviour compared to the reference results of \citet{Serenelli2017}. Specifically, the mass estimates $M$ are generally biased towards higher values across all phases. The median systematic relative difference is approximately 5.3\%  in the MS and 6.8\% in the SGB, with MAD of 5.3\% and 5.9\% respectively. Notably, in this scenario, the clear difference in the level of agreement with \citet{Serenelli2017} between the MS and SGB evolutionary phases, which was evident in scenarios A and B, is not observed. This is attributed to a worsening of the agreement in the MS phase, as the SGB results show an average consistency with $M_S$ similar to that achieved in the scenarios previously discussed.
A star-by-star comparison of the masses estimated under scenario A with those from scenario C further highlights the differences. This comparison reveals a median difference of $-4.7\%$ (in the sense of A versus C) in the MS, while the SGB shows a much smaller median difference of 0.9\%. Aside from being highly statistically significant (paired $t$-test $P \ll 0.001$), this divergence is astrophysically relevant because it carries a considerable impact on the age estimation or the characterization of planet host stars.

The analysis of mass differences between the fundamentally different approaches of scenario A and scenario C is further influenced by the adopted BCs, a point that warrants discussion. As has been shown in the literature \citep[e.g.][]{goodness2021, Ricci2025}, the specific choice of BCs used to calculate synthetic photometry significantly shifts the position of isochrones in the colour magnitude diagram, directly biasing the fitting of observational data. Consequently, the scope of applicability of any calibration aiming to link photometric and asteroseismic clocks is  restricted to the specific stellar models and the specific BCs adopted during the analysis, making a broad generalization of the results very difficult.
To further investigate the impact of this input on the estimated stellar parameters, we repeated the fitting process using identical stellar models but with \textit{Gaia} magnitudes computed from the MARCS2008 synthetic spectra \citep{Gustafsson08} instead of the original ALLARD2011-based photometry. As discussed in \citet{Ricci2025}, the MARCS2008 models exhibit a systematic offset towards lower $BP-RP$ colour compared to the PHOENIX2011-based models, holding all other inputs constant. This shift, which is not constant across different stellar evolutionary phases, induces a differential bias in the estimated parameters. A star-by-star comparison of the results obtained using the two different BC sets reveals that the stellar masses estimated using the MARCS2008 models are systematically lower than those from ALLARD2011 by about 0.015 $M_{\sun}$ in the MS and 0.030 $M_{\sun}$ in the SGB; furthermore, when compared to the asteroseismic estimates by \citet{Serenelli2017}, the alternative BCs introduce a median relative difference of 3.7\% in the MS and 4.2\% in the SGB. Therefore, the detected systematic differences in mass estimates due to the adoption of alternative BCs are not negligible for population estimates, as they amount to about half of the random error. They are even more critical for the determination of the single star parameter, because the mass discrepancy between alternative BCs is larger than 0.04 $M_{\sun}$ for approximately 10\% of the sample and can be as large as 0.085 $M_{\sun}$.

\subsection{Age estimates}\label{sec:age-estimate}

\begin{figure*}
        \centering
        \includegraphics[width=18.4cm,angle=0]{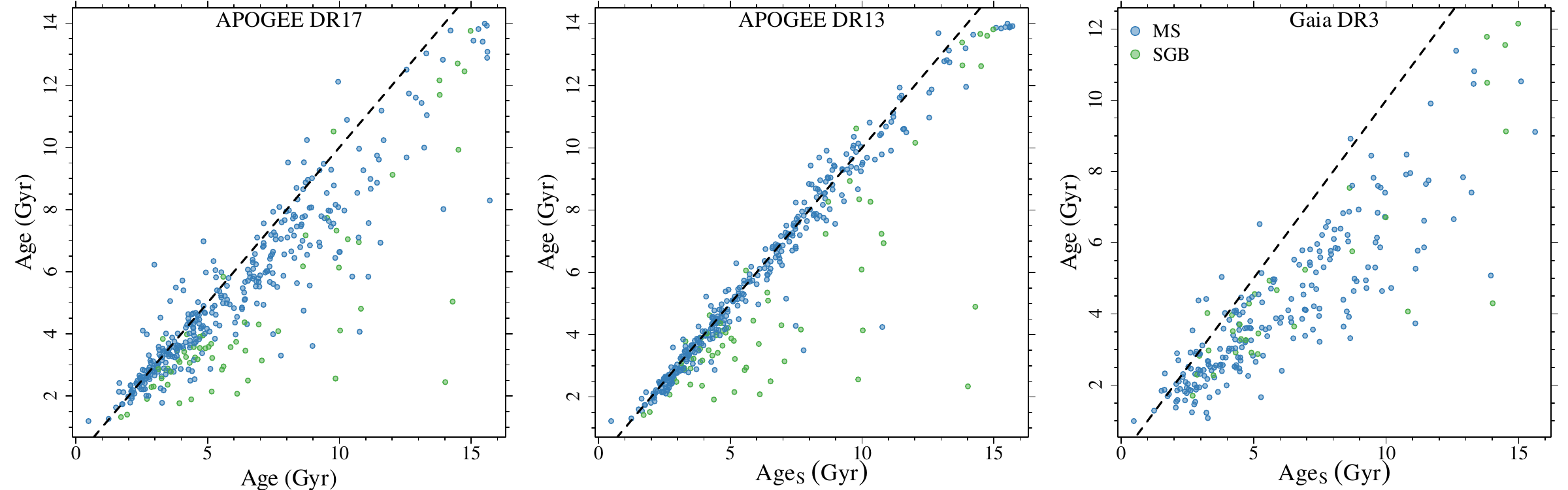}
        \caption{Same as Fig.~\ref{fig:mass} but for age differences. {\it Left}: Scenario A. {\it Middle}: Scenario B. \textit{Right}: Scenario C. The scenario C ages are inferred with SCEPtER from \textit{Gaia} DR3 absolute magnitudes and APOGEE chemical constraints; they are not \textit{Gaia} catalogue ages.  }
        \label{fig:age}
\end{figure*}

The detected mass discrepancies directly impact the determination of stellar ages. The agreement between estimates obtained under the three investigated scenarios and those reported by \citet{Serenelli2017} is illustrated in Fig.~\ref{fig:age}. 
When adopting the scenario A constraints of APOGEE DR17, the median relative age discrepancies are $-8.7\%$ and $-28\%$ in the MS and SGB, respectively, with a MAD of 13\% and 15\%. Comparing these discrepancies to the median relative statistical error in the asteroseismic age determination (approximately 17\%), we observe a significant offset in the SGB and a non-negligible bias in the MS.
The agreement with \citet{Serenelli2017} is clearly improved by adopting the same observational constraints, as shown by scenario B. This scenario demonstrates a noticeable agreement in the MS, yielding a median relative age difference of $-1.9\%$. However, similar to the mass estimates, the discrepancy increases significantly to $-16.8\%$ in the SGB. The MAD is also substantially reduced in the MS, dropping to 6.8\%, but remains high at 16\% in the SGB.
Overall, this investigation supports the claim that, when operating over identical input constraints, the differences in stellar models have a minor impact on the estimated ages, provided the analysis is restricted solely to MS stars.

\begin{figure}
        \centering
        \resizebox{\hsize}{!}{\includegraphics{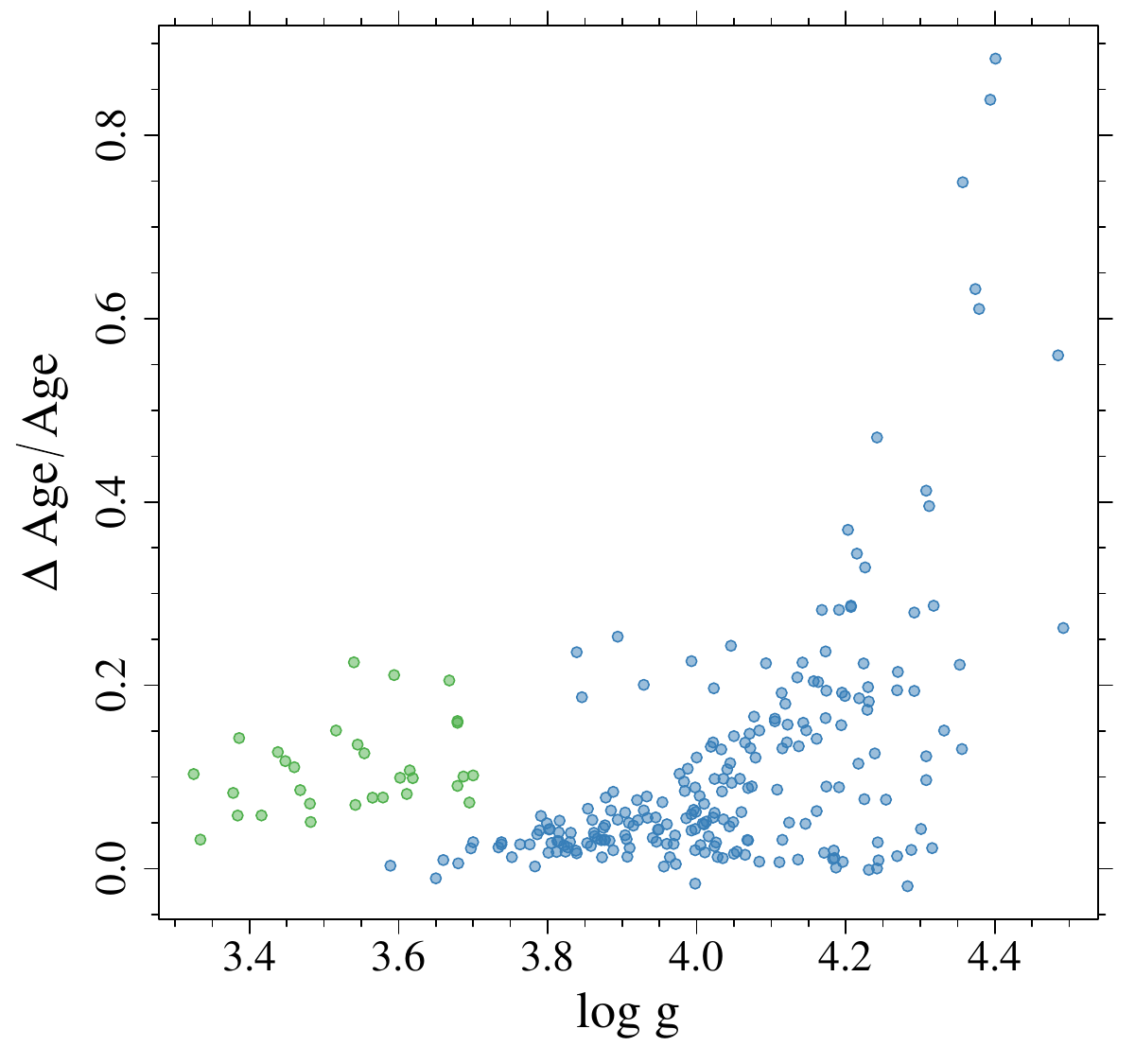}}
        \caption{Relative difference in the age estimates obtained by fitting \textit{Gaia} magnitudes adopting different BCs in the stellar-model calculations as a function of $\log g$. The colour coding is as in Fig.~\ref{fig:cmd}. }
        \label{fig:agediff}
\end{figure}

When the seismic constraints are replaced by \textit{Gaia} absolute magnitudes in scenario C, while retaining APOGEE DR17 [Fe/H] and [$\alpha$/Fe] as chemical constraints, the agreement with \citet{Serenelli2017} is poor, a result expected given the systematic differences previously discussed in the estimated masses.
The initial results for scenario C show median relative age discrepancies of approximately $-27\%$ in the MS and $-24\%$ in the SGB, both with a MAD of 16\%. Similarly to mass determination, a change in the BCs used to compute synthetic photometry results in a notable shift in these discrepancies, which decrease to approximately $-21\%$ and $-17\%$ when using the MARCS2008 models. 

The dependence of age estimates on the adopted BCs is directly illustrated by comparing the results obtained using the alternative BC sets. This comparison is presented in Fig.~\ref{fig:agediff}. The figure shows the relative difference in age estimates as a function of $\log g$; a positive value indicates that the age determined using the ALLARD2011 models is lower than the corresponding age derived using the MARCS2008 models.
It is apparent that at the upper end  $\log g$ the discrepancies can be quite large, being greater than 50\% for a few objects. 

\begin{figure}
        \centering
        \resizebox{\hsize}{!}{\includegraphics{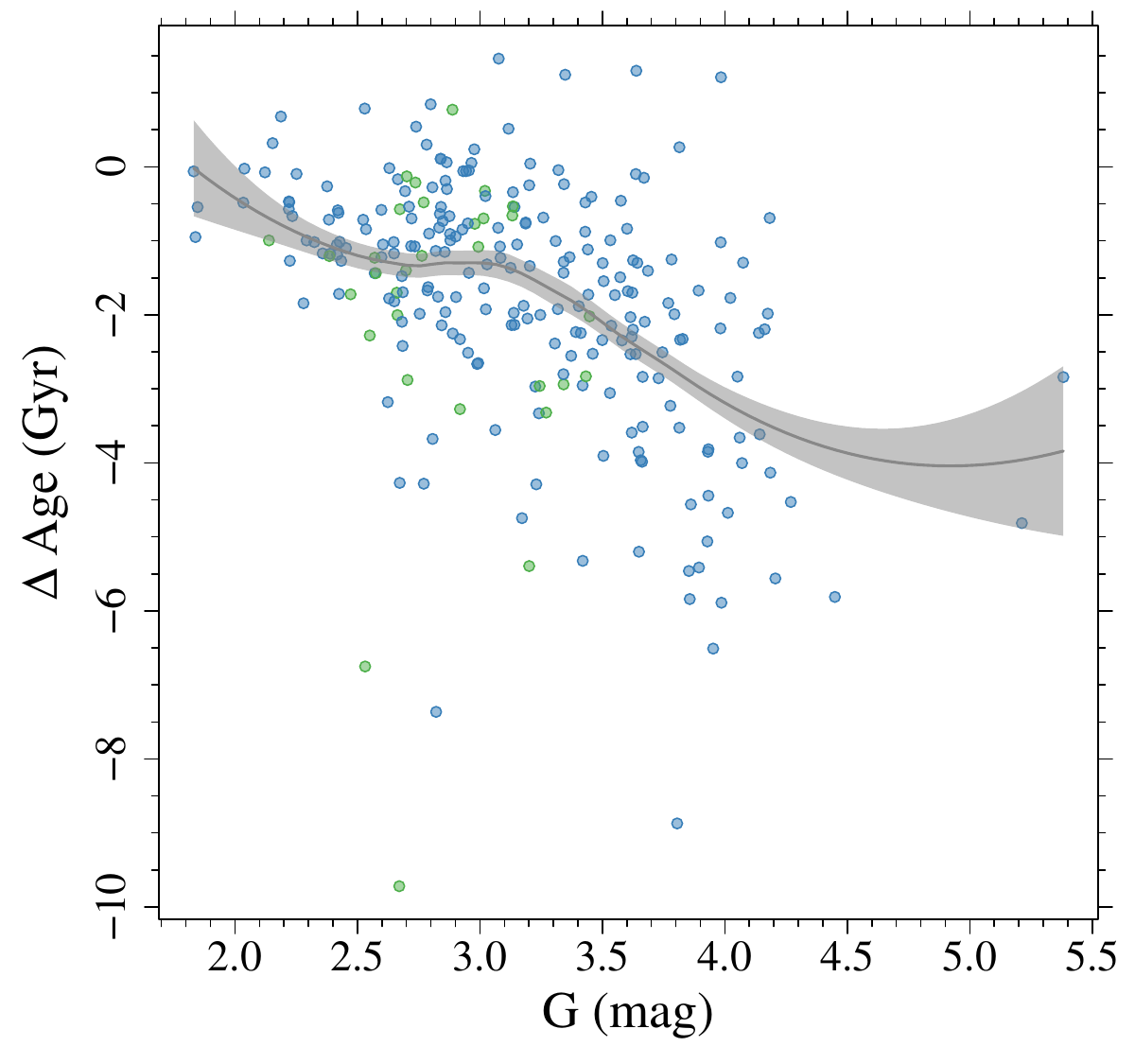}}
        \caption{Difference in the age estimates under scenario C as a function of absolute \textit{Gaia} $G$ magnitudes. 
     A negative value indicates that this scenario C age is younger than the asteroseismic age.
    The colour coding is as in Fig.~\ref{fig:cmd}. The grey line is a smoother of the data and the grey region shows the $1\sigma$ confidence interval for the smoother. }
        \label{fig:agediffG}
\end{figure}

A star-by-star comparison between scenario A and scenario C further shows that the \textit{Gaia} magnitude-based fit systematically underestimates stellar ages in the MS by about 20\% compared to the asteroseismic-based estimates. This underestimation drops to 12\% when the MARCS2008 BCs are adopted.
These results demonstrate that stellar clocks based upon different, albeit individually very precise, observables, such as asteroseismic global parameters and \textit{Gaia} photometric magnitudes, are substantially biased. This dependency makes the comparison of ages derived from different datasets quite problematic. Moreover, the impact of BCs on this calibration plays a non-negligible role, confirming that a calibration developed for a specific set of stellar models may not be reliably applied to other models.

Notably, the age discrepancy between asteroseismic and \textit{Gaia}-based fits is not uniform across the $G$ magnitude range. As illustrated in Fig.~\ref{fig:agediffG}, the difference is relatively constant at approximately $-1$ Gyr for brighter stars up to $G \approx 3.0$ mag (where a negative value indicates that the \textit{Gaia}-based age is younger than the asteroseismic age). 
However, this discrepancy expands to $-3$ Gyr as $G = 4.0$ mag approaches. Although derived from field stars, this trend can be generalized with some caution to the isochrone fitting of stellar clusters, particularly sparsely populated open clusters. 
Because clusters contain stars at various evolutionary stages in an inhomogeneous distribution, a higher concentration of stars in magnitude ranges with larger biases will lead to a more significant discrepancy between ages inferred from asteroseismology and isochrone colour-magnitude fitting. In fact, similar discrepancies are found in the recent literature \citep[e.g.][]{Brogaard2023, Palakkatharappil2023, Tayar2025} and several explanations have been proposed for them. 
 
\section{Data-driven stellar age prediction using \textit{Gaia} DR3}\label{sec:agemachine}

\subsection{Alternative model set-up}

To overcome the discrepancies discussed in the previous section, we developed a statistical, data-driven transfer model that estimates ages from observed \textit{Gaia} quantities without requiring a new fit to the stellar-evolution grid for each target. Our aim is therefore to develop a statistical model that uses the asteroseismically estimated ages from scenario A as targets and the extinction-corrected absolute \textit{Gaia} $G$, $BP$, and $RP$ magnitudes together with a metallicity estimate as predictors. It is important to acknowledge that these predictions will nonetheless inherit the stellar-model dependencies present in the age scale used for training.
Similar approaches to age estimation exist already in the literature \citep[e.g.][]{Chen2016, Wu2018, Sanders2018, Ciuca2021, Xiang2022, Anders2023b, Boulet2024, Casamiquela2024}. 
These studies, often restricted to RGB stars, propose various predictive models for stellar ages -- derived from isochrone fitting or asteroseismology -- by adopting different sets of observables. While some are limited to chemical input, others leverage the availability of high-precision \textit{Gaia} magnitudes.
Building upon this concept, our primary interest is to use a final predictor vector drawn from the \textit{Gaia} catalogue: extinction-corrected absolute $G$, $BP$, and $RP$ magnitudes and a \textit{Gaia} metallicity estimate.  For the present sample, the absolute magnitudes were constructed using the parallax and extinction treatment described in Sect.~2.1, including the external three-dimensional dust map. A new user must therefore provide corrected absolute magnitudes, rather than raw apparent magnitudes alone. However, the baseline model does avoid the external spectroscopic cross-match required by models that use [Fe/H] and [$\alpha$/Fe] from surveys such as APOGEE or LAMOST \citep{Cui2012}, because its metallicity predictor is the \textit{Gaia} GSP-Phot [M/H] estimate.
Moreover, we are interested in extending the model's applicability beyond general population estimates to include robust single-star age prediction. To achieve this, particular care must be taken in the accurate modelling of the predictive interval for the resulting age estimates, as uncertainty quantification is fundamental for individual objects. The development and rigorous validation of this model constitute the primary scope of this section.

The first decision involves selecting the appropriate input data for model building. Apart from the absolute magnitudes in the $G$, $BP$, and $RP$ bands, metallicity is the most important complementary information for age prediction. \textit{Gaia} DR3 provides metallicity estimates [M/H] from two different sources. Metallicity estimates from GSP-Phot are available for about 470 million sources, while stellar atmospheric parameters derived from the analysis of the Radial Velocity Spectrometer spectra by the DPAC/GSP-Spec module are available for about 5.6 million stars \citep{RecioBlanco2023}.
Both determinations are known to be affected by systematic biases, and extensive calibrations with external surveys have been discussed in the literature \citep{RecioBlanco2023, Andrae2023}. Using these estimates at their face value is generally not recommended.
Given the much broader availability of GSP-Phot estimates, we attempt to use this as the primary input, but we also test the difference in the model's predictive power when adopting GSP-Spec data. Regarding the inherent bias, we adopt the strategy that the GAM, due to its non-linear modelling capabilities, is capable of intrinsically accounting for systematic bias in the input variables \citep{Hastie1986, Wood2017}.
We tested this hypothesis by comparing model performance using both uncalibrated metallicities and metallicities calibrated according to \citet{RecioBlanco2023} and \citet{Andrae2023}. In the validation performed, calibrated metallicities did not improve the adopted performance metric relative to the uncalibrated values. We therefore retained the GSP-Phot catalogue metallicities for the baseline model.

\begin{figure*}
        \centering
        \includegraphics[width=18.4cm,angle=0]{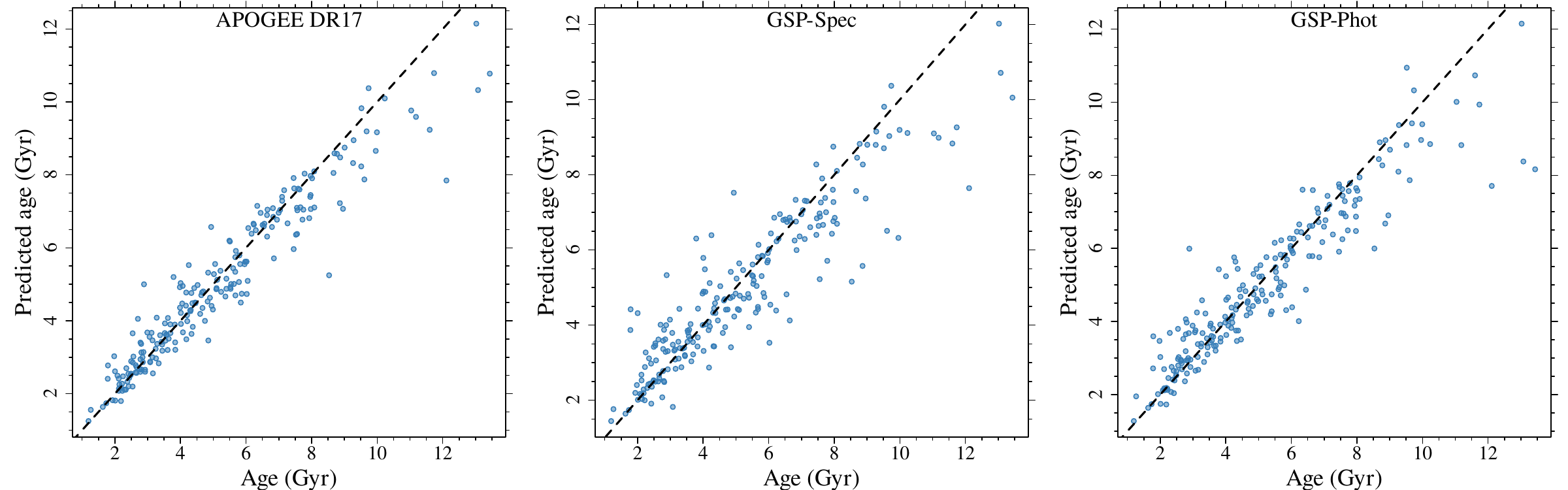}
        \caption{Scatterplot of the predicted vs asteroseismic ages for the three tested GAMs. {\it Left}: GAM adopting \textit{Gaia} magnitudes supplemented with [Fe/H] and [$\alpha$/Fe] from APOGEE DR17. {\it Middle}: Same but adopting \textit{Gaia} magnitudes and [M/H] from GSP-Spec. {\it Right}: Same as the left panel but adopting \textit{Gaia} magnitudes and [M/H] from GSP-Phot. GSP-Spec and GSP-Phot provide \textit{Gaia} DR3 [M/H] predictor estimates, whereas scenario C adopts the APOGEE [Fe/H] and [$\alpha$/Fe] abundances. In all panels, the reference ages are the scenario A SCEPtER ages used as the training labels; the ordinate shows the corresponding Age Machine predictions.  }
        \label{fig:agemachine}
\end{figure*}

As detailed in Sect.~\ref{sec:statmod}, the baseline model for stellar age estimation uses $G$, $BP$, $RP$ magnitudes and [M/H] from the \textit{Gaia} GSP-Phot module as input variables. We restricted our analysis and training to the 224 stars in the MS because age comparisons with estimates from \citet{Serenelli2017} showed minimal differences in the MS phase but substantial discrepancies in the SGB phase.
For a rigorous comparison, we trained two alternative models, a model using [M/H] from \textit{Gaia} GSP-Spec module and a model incorporating both [Fe/H] and [$\alpha$/Fe] from the external APOGEE DR17 spectroscopic survey.

\subsection{Assessing the model performances}

\begin{table}
\caption{GAM models with their performances over training and test datasets. }\label{tab:mod}
\centering
\begin{tabular}{lccc}
  \hline\hline
  Model & MSE test (Gyr$^2$) & MAD training & MAD test\\
  \hline
GSP-Phot &    2.12 & 11.5\% & 18.9\% \\
GSP-Spec &   2.64 & 13.2\% & 22.5\%\\
APOGEE &  3.28 & 10.4\% & 17.8\%\\
   \hline
\end{tabular}
\end{table}

The performance of the three models was assessed using the explained deviance, a measure of fit on the training data, and the mean squared error (MSE) on unseen data, which is a key indicator of generalizability \citep{Hastie2009}.
The models fit the training data well, with the model using APOGEE chemical data achieving the highest explained deviance (97.4\%). However, the differences in fit between all three models were small (the baseline model achieved 96.8\% and the GSP-Spec model achieved 94.7\%).

We validated the ability of the models to generalize using the robust combined 20x2 cross-validation $F$-test, which compares the MSEs of the models on completely unseen data (see Appendix~\ref{sec:app}).
The test detected no significant differences in generalization ability between the baseline model and the GSP-Spec model ($F=1.92$, $P=0.07$), nor between the baseline model and the APOGEE-trained model ($F=1.37$, $P=0.22$). This indicates that all three models generalize equally well and do not suffer from significant over-fitting issues. Despite the lack of significant statistical difference, the baseline model showed the lowest mean MSE on unseen test data at 2.12 Gyr$^2$. The GSP-Spec model had an MSE of 2.64 Gyr$^2$, and the APOGEE-trained model had the highest MSE at 3.28 Gyr$^2$. This result  suggests that the baseline model  has the best empirical generalizability.

\begin{figure}
        \centering
        \resizebox{\hsize}{!}{\includegraphics{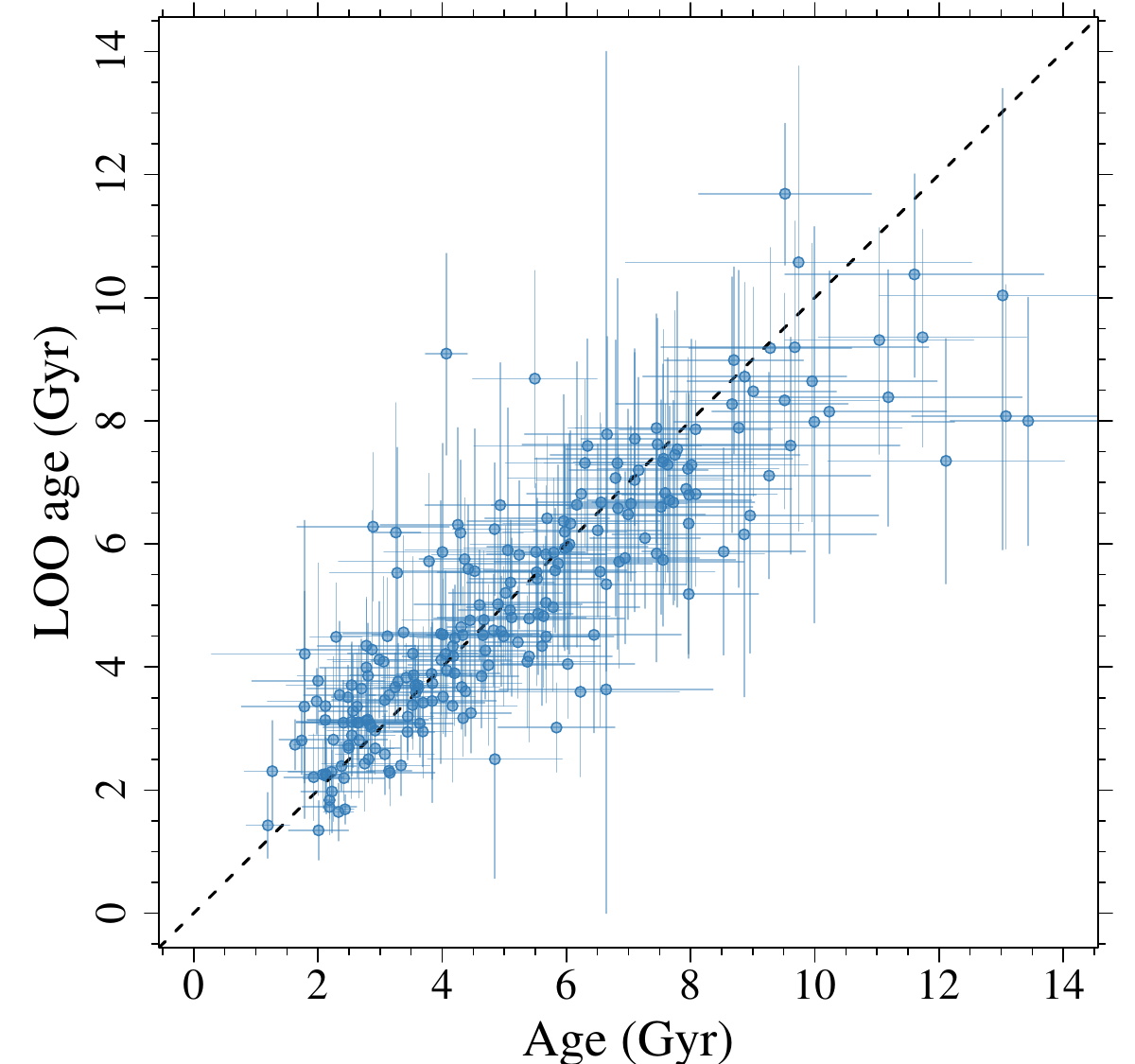}}
        \caption{Comparison of ages from leave-one-out cross validation for the GSP-Phot GAM model with asteroseismic ones. The horizontal bars show the uncertainties of the scenario A SCEPtER reference ages, while the vertical bars show the central 68\% predictive intervals of the leave-one-out Age Machine predictions. }
        \label{fig:loo}
\end{figure}

We distinguish the uncertainty assigned to an individual prediction from the scatter of prediction residuals. The former is given by the central 68\% interval of the posterior predictive distribution for each star; the latter is assessed from the differences between the point predictions and the scenario A SCEPtER reference labels, using metrics such as MAD and MSE on held-out data.
To evaluate the precision of individual age predictions, we quantified the scatter between the estimated age and the target asteroseismic age.
Figure~\ref{fig:agemachine} illustrates the predictions of all three models against the target asteroseismic ages. The plot shows the reduced scatter achieved by the APOGEE model in the training set.
The MAD of the relative age differences between the predicted and asteroseismic ages provides a robust measure of precision. They range from 10.4\% for the APOGEE-based model to 13.2\% for GSP-Spec model. When tested on unseen data using Monte Carlo experiments (three-quarter training, one-quarter testing splits), the precision of all models decreased. The baseline model achieved a competitive 18.9\% MAD in the unseen data. These levels of agreement are highly satisfactory given the context of existing literature, where reported relative age errors typically range from 15\% to 30\%, for models that utilize supplementary chemical information. Moreover, the achieved precision of the baseline model is consistent with the intrinsic uncertainty of the asteroseismic ages themselves; the mean relative error in the full MS dataset is, in fact, 20.8\%. The performance of the tested models are summarized in Tab.~\ref{tab:mod}.

To assess the ability of the Bayesian hierarchical model to provide reliable and robust predictive intervals for its predictions, we adopted a leave-one-out (LOO) cross-validation strategy \citep{Hastie2009}. In this approach, the GSP-Phot model is iteratively fitted to the full dataset while withholding one observation to be used for prediction. The results are illustrated in Fig.~\ref{fig:loo}.
The median relative predictive uncertainty from the LOO analysis is 22.6\%. This star-by-star uncertainty includes the propagated contributions represented in the predictive distribution and is distinct from the residual scatter of the point predictions, which is quantified separately above. A comparison between the two age sets reveals a discrepancy exceeding the $1 \sigma$ level for 37 stars, representing 16.4\% of the analysed sample. This frequency of disagreement is consistent with the theoretical expectation under the hypothesis that both variables are normally distributed and estimate the same quantity\footnote{A toy model based on linear regression indicates that a similar $1 \sigma$ inconsistency is expected for 15.7\% of the sample.}. This suggests that the method for computing prediction intervals is statistically sound and appropriate for its purpose.

As reported in the literature for various classes of machine learning predictive models \citep[e.g.][]{Mackereth2019, Leung2019, Ciuca2021, Anders2023b, Boulet2024, StoneMartinez2025}, our GAM is partially affected by regression dilution, manifested as a systematic underestimation of the age of the oldest stars in the sample (see Fig.~\ref{fig:loo}). This effect has several causes. First, older stars often possess larger uncertainties in their asteroseismic age estimates, resulting in lower statistical weights within the GAM framework. Second, the model is affected by data scarcity at the high-age end of the distribution. Similarly to neural network behaviours, the GAM prioritizes fitting the most populated data ranges, and the splines lack sufficient information to adapt to the sparse region of older stars. While we explored data augmentation and oversampling techniques (see \citealt{Chawla2002}, and \citealt{Ciuca2021}, \citealt{Almannaei2026}  for applications to stellar ages prediction), we found that although these methods partially mitigate the underestimation in the high-age tail, they introduce undesirable variance in the intermediate age range. Since these techniques rely on oversampling the stars with the most uncertain ages, we elected not to adopt them, prioritizing the accuracy of the model in the region not re-populated by the augmentation algorithm. Further details are provided in Appendix~\ref{sec:augment}.

The final statistical model produces rapid age predictions and their central 68\% predictive intervals from absolute \textit{Gaia} magnitudes and GSP-Phot metallicity. These predictions are calibrated to the scenario A SCEPtER reference ages: applying the trained model does not require a new stellar-grid fit for each target, but the resulting ages retain the stellar-model dependencies of the training labels.
Clearly, the model predictions are reliable only when applied to new data within the parameter space covered by the training set. Specifically, the model is validated for \textit{Gaia} magnitudes between 1.9 and 5.3 mag for $G$ and 1.4 to 4.7 mag for $RP$. While the GSP-Phot metallicity [M/H] in our sample ranges from $-1.2$ to 0.4 dex, the scarcity of data below $-0.8$ dex, represented by only two stars, leads us to recommend this value as the practical lower limit for the application of reliable models.

\section{Conclusions}\label{sec:conclusions}

We investigated the calibration of different stellar clocks for single MS stars, adopting as targets the objects in the APOKASC catalogue for MS and SGB stars \citep{Serenelli2017}. 
Using asteroseismic global quantities from the APOKASC catalogue, we estimated stellar masses and ages adopting the SCEPtER pipeline \citep[][]{scepter1,eta}, which is able to provide stellar parameters given an arbitrary set of observables, relying on a dense grid of pre-computed stellar models. Our analysis utilized a set of stellar models calibrated to track the evolution of $\alpha$-element abundances with [$\alpha$/Fe] \citep{Valle2024cno}.
A first estimate was obtained using atmospheric parameters from \citet{Serenelli2017} (based on APOGEE DR13), and a second one, updating these parameters to APOGEE DR17 \citep{Abdurrouf2022}. Finally, we cross-matched these stars with the \textit{Gaia} DR3 catalogue to obtain absolute magnitudes in the $G$, $BP$, and $RP$ bands.
These values, along with metallicity estimates from APOGEE DR17, were then processed through the SCEPtER pipeline to obtain a third set of estimated stellar parameters. 

Comparison of our results with those of \citet{Serenelli2017} showed a high consistency. For MS stars, we found a bias of 0.7\% in mass and 1.9\% in age when using identical inputs, and 0.9\% in mass and 8.7\% in age when the revised APOGEE DR17 data were adopted. However, the agreement was significantly poorer in the SGB phase; this is linked to differences between effective temperature scales, a problem previously analysed in depth for the RGB phase \citep[see][]{Valle2024age}.
Notably, the comparison between the scenario A seismic SCEPtER results and the scenario C SCEPtER results inferred by fitting \textit{Gaia} DR3 absolute magnitudes and APOGEE chemical constraints revealed a significant discrepancy, although both are based on identical stellar model computations.  Relative to Serenelli et al. (2017), scenario C masses are substantially biased toward higher values by 5.3\% in the MS, resulting in a significant underestimation of age ranging from 2 Gyr in the turn-off region to 4 Gyr for less evolved stars.

This lack of consistency between these two stellar clocks raises significant questions about the feasibility of combining age estimates from these different methods. To address this, we developed the Age Machine, a Bayesian hierarchical statistical model designed to transfer the scenario A asteroseismically anchored stellar-model age scale to stars with suitable \textit{Gaia} catalogue predictors. After testing several alternatives, we adopted extinction-corrected absolute \textit{Gaia} magnitudes together with [M/H] from the \textit{Gaia} GSP-Phot pipeline as the baseline predictor set. This choice removes the need for an external spectroscopic cross-match for the metallicity predictor, but the absolute magnitudes still require the distance and extinction preprocessing described in Sect.~2.1. The statistical model can be applied to MS stars within the training range, that is, $G \in $ (1.9, 5.3) mag, $BP \in$ (1.4, 4.7) mag, and GSP-Phot [M/H] $\in$ (-1.2, 0.4) dex. To avoid error underestimation \citep[see e.g.][]{Ciuca2021,  StoneMartinez2025, Almannaei2026}, extreme care was taken to accurately model star-by-star predictive intervals. The training targets are the stellar-model ages $\tau$ inferred with SCEPtER in scenario A from global seismic observables and APOGEE DR17 atmospheric constraints, with their SCEPtER uncertainties propagated as label uncertainties. For each new star, the GAM provides the predicted age on the scenario A reference scale, while the GLM models the uncertainty of the reference-age scale; together with the propagation of the observational uncertainties, these components define the central 68\% predictive interval. 

The model performance demonstrates a strong agreement with the scenario A SCEPtER reference ages. Specifically, the model achieved a MAD of 18.9\% on unseen data, which is in line with existing models in the literature. Leave-one-out cross-validation yields a small global median bias relative to the adopted reference scale, but the predictions are not uniformly unbiased: the oldest stars show the systematic age underestimation documented in Fig.~\ref{fig:loo} and Appendix~\ref{sec:augment}. The demonstrated performance therefore concerns precision and agreement with the scenario A SCEPtER scale, not model-independent absolute accuracy. The median relative predictive uncertainty is 22.6\%, whereas the scatter of prediction residuals is quantified separately by the MAD; the former is only slightly higher than the 20.8\% mean relative uncertainty of the reference ages.

While the Age Machine performance is currently satisfactory, there is clear potential for refinement. The upcoming PLATO mission \citep{Rauer2025} is expected to significantly expand the sample of solar-like MS planet-host stars \citep{Goupil2024, Cabrera2026}, providing high-accuracy asteroseismic global parameters. Concurrently, future \textit{Gaia} data releases (DR4 and DR5) will substantially improve the precision of both photometric and astrometric parameters for these targets. The availability of a larger and  uniform dataset will enable better coverage of the stellar parameter space, ultimately enhancing model performance, particularly in regimes where current predictions exhibit slight systematic offsets, such as at ages exceeding 10 Gyr.

Beyond improving the calibration itself, a larger PLATO seismic sample would make it possible to use the Age Machine as a transfer function from the seismic reference scale to \textit{Gaia} stars with comparable observables but no seismic detections, including stars outside the PLATO fields. This is potentially valuable for exoplanet studies, where a common stellar-age scale can provide a consistent temporal context for planetary and atmospheric evolution. The need is particularly relevant to precursor science for the Habitable Worlds Observatory (HWO): \citet{Tuchow2025} identify a prioritized set of potential HWO targets, while \citet{Ware2026} show that precise stellar ages are still available for only a minority of the high-priority sample. The Age Machine could therefore complement age measurements for suitable stars that lie within its calibrated parameter domain. This remains a prospective application: the present model is not validated across the full population of Sun-like stars, and we do not claim that its current precision satisfies any HWO-specific age requirement.

In summary, the Age Machine transfers the asteroseismically calibrated SCEPtER age scale to MS stars using \textit{Gaia}-based observables. Once trained, it avoids a new evolutionary-grid fit for each target and therefore provides a scalable route to large-sample stellar dating; it does not remove the stellar-model dependencies of the reference age scale or establish model-independent absolute age accuracy.
This approach is especially appealing for the MS phase because the detection of precise asteroseismic parameters for these stars is typically restricted to nearby bright targets due to their low oscillation amplitudes and high signal-to-noise requirements \citep[see e.g.,][]{Chaplin2011}. The Age Machine is publicly available for the community via its online interface.

\begin{acknowledgements}
G.V., P.G.P.M. and S.D. acknowledge INFN (Iniziativa specifica TAsP) and support from PRIN MIUR2022 Progetto "CHRONOS" (PI: S. Cassisi) finanziato dall'Unione Europea - Next Generation EU.
\end{acknowledgements}

\bibliographystyle{aa}
\bibliography{allbib}

\appendix

\section{Hierarchical Bayesian formulation}\label{sec:app}

\begin{figure*}
    \centering
    \begin{tikzpicture}[
        auto,
        node distance=1.35cm,
        >={Latex}]
        \node [block, fill=yellow!20, text width=5.9cm] (labels) {{\bfseries Training labels:\\ scenario A SCEPtER ages}\\
                $\tau \pm \sigma_{\tau}$ from global seismic observables +\\
                APOGEE DR17 atmospheric constraints\\
                $y=\ln[\tau/(14\,\mathrm{Gyr}-\tau)]$,\\ $\sigma_y=\sigma_{\tau}\left|dy/d\tau\right|$};
        \node [coordinate node, below=of labels] (split) {};
        
        \node [block, fill=red!20, left=of split, text width=5.9cm] (model) {{\bfseries Age model (GAM)}\\
                {\bfseries Predictors:} $G, BP, RP, {\rm [M/H]}$\\
                {\bfseries Target:} scenario A $y$; \\ weights from $\sigma_y$};
        
        \node [block, fill=red!20, right=of split, text width=4.7cm] (sigmaY) {{\bfseries Age uncertainty model (GLM)}\\
                {\bfseries Target:} $\sigma_y$\\
                {\bfseries Predictor:} $G$};
        
        \node [block, fill=cyan!10, below=of model, text width=4.8cm] (MH) {{\bfseries GAM coefficient uncertainty}\\
                MCMC Metropolis--Hastings};
        
        \node [block, fill=blue!10, right=of MH, text width=4.8cm] (new) {{\bfseries New Gaia target}\\
                $G, BP, RP, {\rm [M/H]}$\\
                predictor uncertainty propagated};
        
        \node [block, fill=green!20, below=of new, text width=5.6cm] (full) {{\bfseries Age Machine output}\\
                posterior predictive age on the scenario A scale\\
                point prediction + central 68\% interval};
        
        \draw [->, line width=0.3mm] (labels) -| (model);
        \draw [->, line width=0.3mm] (labels) -| (sigmaY);
        \draw [->, line width=0.3mm] (model) -- (MH);
        \draw [->, line width=0.3mm] (MH) |- (full);
        \draw [->, line width=0.3mm] (new) -- (full);
        \draw [->, line width=0.3mm] (sigmaY.east) -- ++(0.8,0) |- (full.east);
    \end{tikzpicture}
    \caption{Block diagram of the Age Machine hierarchical framework. Physical stellar age is denoted by $\tau$, while $y=\ln[\tau/(14\,\mathrm{Gyr}-\tau)]$ is the transformed regression response. The training labels are the scenario A SCEPtER stellar-model ages and uncertainties ($\tau,\sigma_{\tau}$) inferred from global seismic observables and APOGEE DR17 atmospheric constraints. \textit{Gaia} photometry and GSP-Phot [M/H] are the baseline predictors. The GAM is fitted to $y$ with weights derived from $\sigma_y$, the GLM describes $\sigma_y$ as a function of $G$, and the final output is the posterior predictive age distribution on the physical $\tau$ scale with its central 68\% interval.}
    \label{fig:model}
\end{figure*}
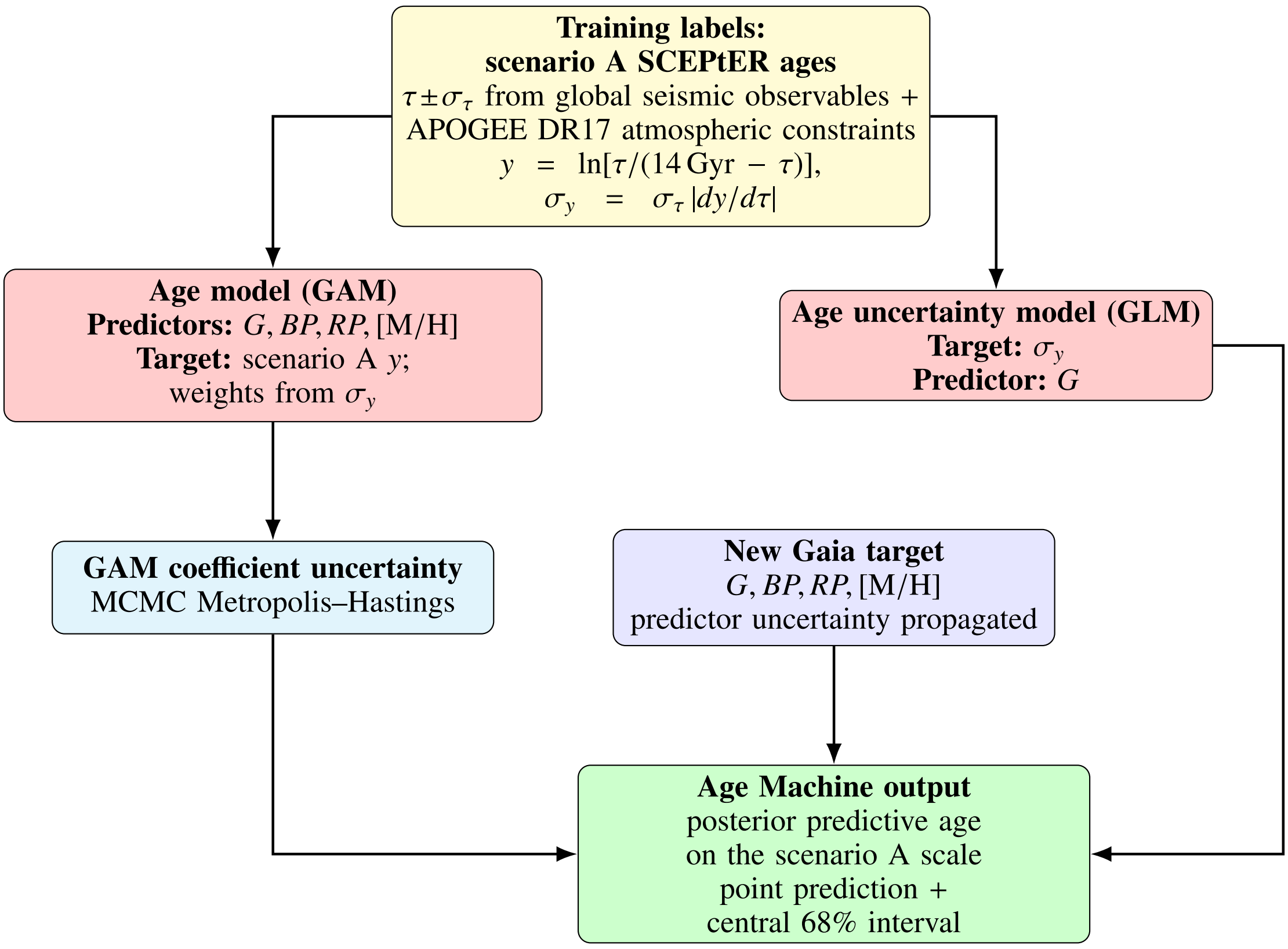

We adopted a Bayesian hierarchical model, the structure of which is illustrated in Fig.~\ref{fig:model}. To capture the dependence of asteroseismic age on the predictors, we utilized GAMs. GAMs are flexible, non-linear statistical frameworks that maintain high interpretability while offering performance comparable to artificial neural networks in mapping complex relationships \citep[see][for a recent review]{Doohan2025}. The following sections detail our methodology and discuss the validation tests performed to verify the model architecture.

\subsection{Model structure}

We denote the physical stellar age by $\tau$ and reserve uppercase $Y$ for the helium mass fraction. The first step of the statistical analysis was applying a logit transformation to $\tau$ (in Gyr) to restrict the model predictions to the range (0, 14) Gyr, compatible with the estimated Universe age,
\begin{equation}
        y = \ln \frac{\tau}{14\,\mathrm{Gyr} - \tau}.
\end{equation}
The uncertainty in the transformed response is obtained from the SCEPtER label uncertainty $\sigma_{\tau}$ as
\begin{equation}
        \sigma_y = \frac{14\,\mathrm{Gyr}}{\tau (14\,\mathrm{Gyr}-\tau)}\,\sigma_{\tau}.
\end{equation}

Given data $\{(y_i, \mathbf{x}_i)\}$ with known label uncertainties $\sigma_{y_i}$, we fitted the GAM
\begin{equation}
        y_i = f(\mathbf{x}_i) + \varepsilon_i,
        \qquad 
        \varepsilon_i \sim N(0, \sigma_{y_i}^2),
\end{equation}
using weights $w_i = 1/\sigma_{y_i}^2$.  
The smooth function $f$ is represented as a penalized regression spline:
\begin{equation}
        f(\mathbf{x}) = \mathbf{b}(\mathbf{x})^\top \boldsymbol{\beta},
\end{equation}
where $\mathbf{b}(\mathbf{x})$ contains spline basis functions  
and $\boldsymbol{\beta}$ are spline coefficients.  
Smoothing parameters are optimized via restricted maximum likelihood.  
The fitted weighted GAM yields the estimated $\widehat{\boldsymbol{\beta}}$  and the  Bayesian covariance matrix $\mathbf{V}_\beta$.

\subsection{Model for observational errors}

To propagate the intrinsic heteroscedasticity into the age estimates, and avoid the underestimations reported by \citet{Ciuca2021} and \citet{Almannaei2026}, we modelled the standard deviation $\sigma_{y_i}$ as a function of the predictors. After investigating the error structure, we found that the relationship could be effectively captured by a generalized linear model  using a Gamma distribution and a log link function, using only \textit{Gaia} absolute $G$ magnitude as predictor. We adopted a quadratic specification for the predictor to account for the non-linear trend in measurement uncertainty
\begin{equation} 
\sigma_{y_i} \sim \text{Gamma}(\mu_i, \phi), \qquad \ln(\mu_i) = \gamma_0 + \gamma_1 G_i + \gamma_2 G_i^2, 
\end{equation} 
where $\gamma_0$, $\gamma_1$ and $\gamma_2$ are the model coefficients and $\phi$ is the precision parameter. This specific combination of the Gamma family and log link ensures that the predicted uncertainties remain strictly positive and accounts for the fact that the variance of measured errors typically increases with their magnitude.
The fitted model provides the estimated observational uncertainty on the original scale as 
\begin{equation} 
\widehat{\sigma}_{y,\mathrm{obs}}(G) = \exp(\widehat{\gamma}_0 + \widehat{\gamma}_1 G + \widehat{\gamma}_2 G^2). 
\end{equation}

We draw the reader's attention to the fact that the implemented Bayesian framework, which utilizes two separate models -- one for the predicted ages and one for the average observational errors as a function of the predictors -- is fundamentally different from a model that simultaneously fits the dependence of both the age and its errors on the predictors\footnote{Such a model can be fit using the \texttt{gaulss} family function in an unweighted GAM fit.}.
The latter approach would potentially address the intrinsic heteroscedasticity in the data, which arises because the age errors are generally lower for young stars (e.g., the mean age error is approximately 0.8 Gyr for stars younger than 6 Gyr but rises to about 1.5 Gyr for stars older than 6 Gyr).
However, this simultaneous fitting model would not fully address the problem of representing the actual uncertainty on a single star's age prediction. This is because its derived error range primarily represents the error in the mean predicted age for a population, and not the required predictive uncertainty for an individual object.

\subsection{MCMC sampling of the GAM coefficients via Metropolis-Hastings}

Although $\widehat{\boldsymbol{\beta}}$ and $\mathbf{V}_\beta$ may be used  
to form a Gaussian approximation $\mathcal{N}(\widehat{\boldsymbol{\beta}},\mathbf{V}_\beta)$ to the posterior, we employed the function 
\texttt{gam.mh} from the \texttt{mgcv} library for the purpose. This function performs Metropolis-Hastings MCMC sampling  
on the spline coefficients.  
Let $\{\boldsymbol{\beta}^{(s)}\}_{s=1}^{S}$ denote the posterior draws.  
This sampling approach is fully Bayesian with respect to the spline  
coefficients, smoothing parameters fixed at their estimates,  
and provides a robust non-Gaussian approximation \citep{Wood2017}.

\subsection{Propagating predictor uncertainty}

When predicting the age of a new object, the observational errors in the \textit{Gaia} magnitudes and metallicity must be accounted for. Failing to do so will result in an underestimation of the final error range.
After several experiments, it appeared that the most relevant impact on the age uncertainty was due to the observational error in the metallicity [M/H]. Therefore, for the sake of simplicity and practical implementation, only the error in this single predictor was propagated into the final age estimates. This decision also eliminated the need to assume a potentially arbitrary covariance matrix for the errors in all predictors.

We considered the observed value as a noisy realisation of a latent variable:
\begin{equation}
        \mathrm{[M/H]}_{\rm obs}
        = \mathrm{[M/H]}_{\rm true} + \epsilon,\qquad 
        \epsilon\sim\mathcal{N}(0,\sigma_{\mathrm{MH}}^2).
\end{equation}
We propagate this  
uncertainty via Monte Carlo perturbation:
\begin{equation}
        \mathrm{[M/H]}^{(k)} = \mathrm{[M/H]} + \epsilon^{(k)},
        \qquad
        \epsilon^{(k)} \sim N(0, \sigma_{\mathrm{MH}}^2).
\end{equation}
For each perturbation $k=1,\ldots,K$, we compute the GAM design matrix  
$\mathbf{X}^{(k)}$ for the perturbed predictors.  
This introduces variability in the covariate space and naturally propagates  uncertainty into the final predictive distribution.

\subsection{Posterior predictive distribution}

For each combination of posterior draw $s$ and predictor perturbation $k$,  
we compute the linear predictor
\begin{equation}
        \eta^{(k,s)} = \mathbf{X}^{(k)} \boldsymbol{\beta}^{(s)}.
\end{equation}
To include observation‐specific uncertainty, we form posterior predictive  
samples by adding simulated observation noise:
\begin{equation}
        y_{\mathrm{pred}}^{(k,s)} 
        = \eta^{(k,s)} + \epsilon_{\mathrm{obs}}^{(k,s)},
        \qquad
        \epsilon_{\mathrm{obs}}^{(k,s)}
        \sim N(0, \widehat{\sigma}_{y,\mathrm{obs}}(G)^2).
\end{equation}
The entire set  
$\{y_{\mathrm{pred}}^{(k,s)}\}$ for $k = 1,\ldots,K$ and $s=1,\ldots,S$  
constitutes the posterior predictive distribution.
The final age estimates were then obtained inverting the logit transformation
\begin{equation}
        \tau_{\mathrm{pred}} = 14\,\mathrm{Gyr}\, \exp(y_{\mathrm{pred}}) / (1 + \exp(y_{\mathrm{pred}}))
.\end{equation}

For each new star, the GAM provides the predicted age on the scenario A reference scale, while the GLM models the uncertainty of the reference-age scale; together with the propagation of the observational uncertainties, these components define the central 68\% predictive interval. The predictive posterior distribution is summarized by its mean $\mu$ and this central interval
\begin{eqnarray}
        \mu &=& \mathbb{E}[\tau_{\mathrm{pred}}],\\
        \mathrm{CI}_{68\%}
        &=& \left(
        \mathrm{Quantile}_{0.16}(\tau_{\mathrm{pred}}),
        \mathrm{Quantile}_{0.84}(\tau_{\mathrm{pred}})
        \right).
\end{eqnarray}

\subsection{Comparing different models}

The chosen predictors $\mathbf{x} = (G, BP, RP, \mathrm{[M/H]})$ represent a minimal and natural choice for the initial baseline fit. However, other data, such as the [$\alpha$/Fe] value, are available in the sample. We therefore tested whether the addition of this predictor to the model resulted in a statistically significant improvement in the agreement between test and predicted ages.

A comparison of the models via the likelihood ratio test is not justified in this case because the models are not nested. This is due to the different bases of the spline functions adopted in the fit. The statistically standard method to perform this comparison is the 5x2-fold $F$-test \citet{Alpaydin1999}, which improves over the 5x2 $t$-test \citep{Dietterich1998}.
This method is specifically designed to minimize the bias and variance issues inherent in the simple $K$-fold test. It is based on repeating a 2-fold cross-validation procedure five times, resulting in a total of 10 training/testing splits. In this manner, the test creates five independent estimates of the variance of the difference in performance, which leads to a more reliable statistical test. The resulting $F$-statistic follows an approximate $F$-distribution with (10, 5) degrees of freedom. As the comparison metric between the models, we adopted the commonly used MSE.
In the paper we adopt a more robust variant of this test, using 20 replications.

\section{Adopted GAM and GLM models and their tests}  \label{sec:apptest} 

\begin{figure}
        \centering
        \resizebox{\hsize}{!}{\includegraphics{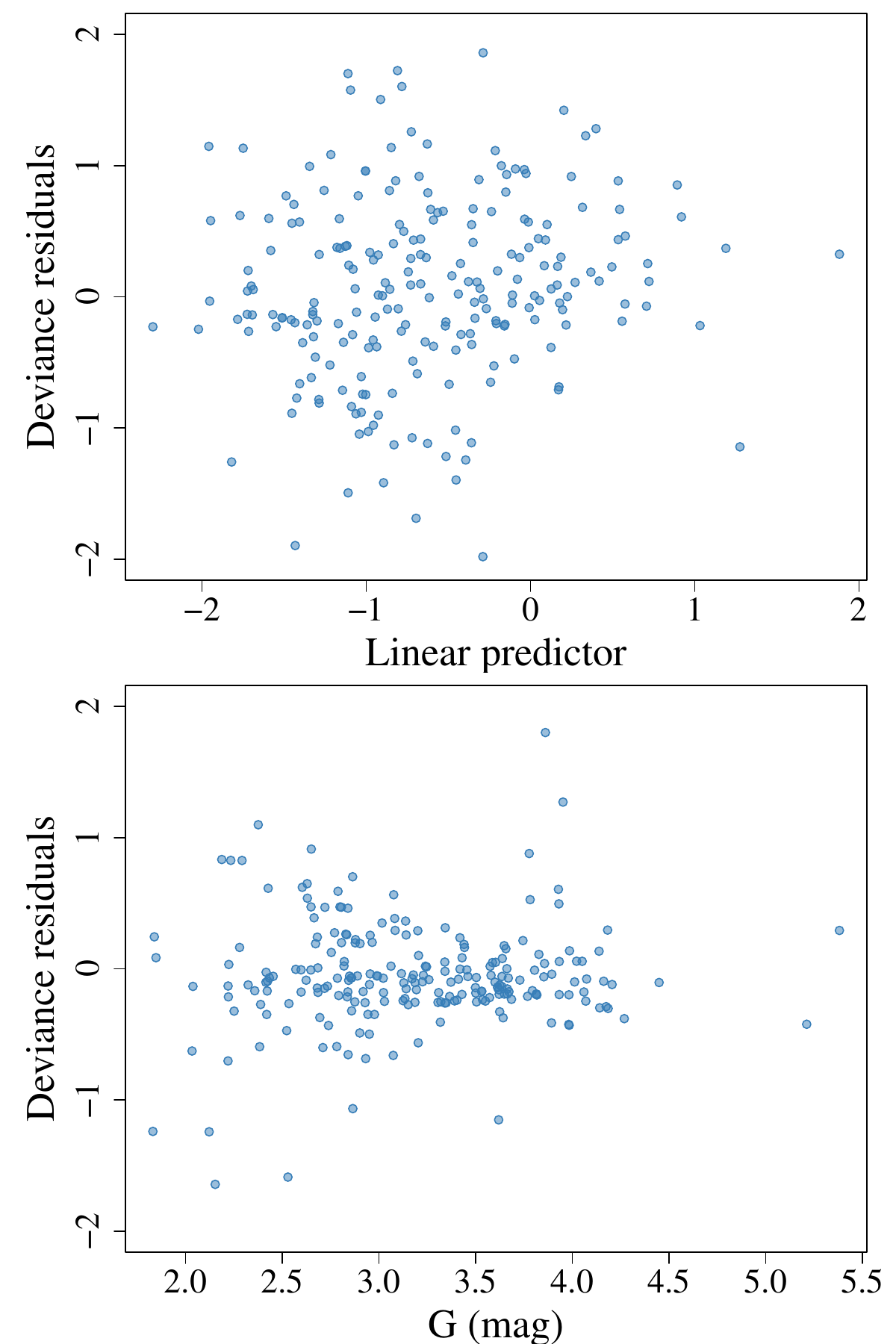}}
        \caption{Deviance residuals for the discussed models. {\it Top}: Residual for the GAM as a function of the linear predictor. {\it Bottom}: Residuals for the GLM as a function of the absolute \textit{Gaia}  $G$ magnitude.
    }
        \label{fig:residuals}
\end{figure}

This section provides information about the exact models specifications and the test carried out to verify their reliability.
The baseline GLM and GAM were fitted in R using the \texttt{glm} and \texttt{gam} functions. 
The exact implementations of our models is   
\begin{lstlisting}[language=R, label={code:GAM}]
# Computing weights
w_y <- 1/ob$Age_error^2 
dy_dz_squared <- (14 / (ob$Age * (14 - ob$Age)))^2
ob$w_transformed <- w_y / dy_dz_squared

# Logit transformation
ob$Age_transformed <- log(ob$Age / (14 - ob$Age))
ob$Age_error_transformed <- ob$Age_error * 14 / (ob$Age * (14 - ob$Age))

# Baseline GAM 
mod.gam <- gam(Age_transformed ~ s(G, BP, RP, mh.p), data=ob, weights=w_transformed)

# GLM for errors
mod.error <- glm(Age_error_transformed ~ G + I(G^2), data=ob, family=Gamma(link=log))
\end{lstlisting}
The \texttt{ob} data frame contains the data used for the fit. In the notation of the main text, the code variables \texttt{Age} and \texttt{Age\_error} correspond to the physical scenario A SCEPtER label $\tau$ and its uncertainty $\sigma_{\tau}$, whereas \texttt{Age\_transformed} and \texttt{Age\_error\_transformed} correspond to $y$ and $\sigma_y$. \texttt{G}, \texttt{BP}, and \texttt{RP} are the absolute \textit{Gaia} DR3 magnitudes. \texttt{mh.p} is the [M/H] estimate from GSP-Phot module.
The functional form of the GAM contains interaction between the predictors, while the GLM contains only $G$ band magnitude as predictor.
The model employs the \texttt{s()} function to represent the predictors. This approach is technically appropriate when the covariates share similar scales and the smoothing surface is expected to be isotropic. While this assumption is plausible for the three \textit{Gaia} magnitudes, it is less certain for the effect of metallicity. Consequently, we tested an alternative model using the \texttt{te()} function, which relaxes this constraint by allowing for anisotropic surfaces. However, this alternative did not  significantly improve the estimates and required much more computational time during both the fitting and prediction phases.

The dimension of the base of spline functions used in the GAM was tested by 
the $k'$ test \citep{Wood2017}, resulting in $k$-index = 1.29 with $P = 1.0$, providing no evidence of an inadequate basis dimension.
The deviance residuals of the GAM and GLM models have been inspected to check for potential problematic issues. Apart from being light-tailed, i.e. more concentrated around zero than expected from a normal distribution, no problems arise in the GAM residuals. Being the \texttt{Age\_transformed} values obtained following a logit transformation, this occurrence is expected but does not invalidate the model \citep{Wood2017}. 
For the GLM there are a couple of potential outliers, but we left these data in the model because their removal does not appreciably modify the results in any appreciable way. Also for this model the residuals are light-tailed. The plot of the residuals, shown in Fig.~\ref{fig:residuals}, shows that the inclusion of the square of the $G$ magnitude was enough to remove any residuals trend.  

We also evaluated an alternative, simpler model using only \textit{Gaia} $G$ magnitude and $BP-RP$ colour, rather than individual $BP$ and $RP$ magnitudes. This streamlined approach offers the advantage of fewer predictors, thereby reducing the risk of over-fitting. While this model yielded a lower deviance explained (94.2\%), as expected, it also demonstrated inferior accuracy on unseen data. Although the $F$-test indicated that the difference in performance is not statistically significant ($P=0.09$), we opted for the full model as our baseline. This decision was further motivated by the simplified model increased median offset between LOO estimated and target ages ($-0.12$ Gyr compared to $-0.05$ Gyr) and a higher median LOO relative age error of 25.7\%. Nevertheless, given the comparable performance of both models, re-evaluating the reduced model on a larger sample size would be highly beneficial.

\section{Data augmentation}\label{sec:augment}

The age GAM suffers from a common issue documented in predictive modelling: poor fit at the extreme ends of the age distribution where data are sparse \citep[e.g.,][]{Mackereth2019, Leung2019, Ciuca2021, Anders2023b, Boulet2024, StoneMartinez2025}. This imbalance causes the model to prioritize the most populated regions of the parameter space. While the penalized maximum likelihood approach of GAMs \citep{Wood2017} renders them somewhat more robust to these effects than other machine learning algorithms, they are not immune to them.

\begin{figure}
        \centering
        \resizebox{\hsize}{!}{\includegraphics{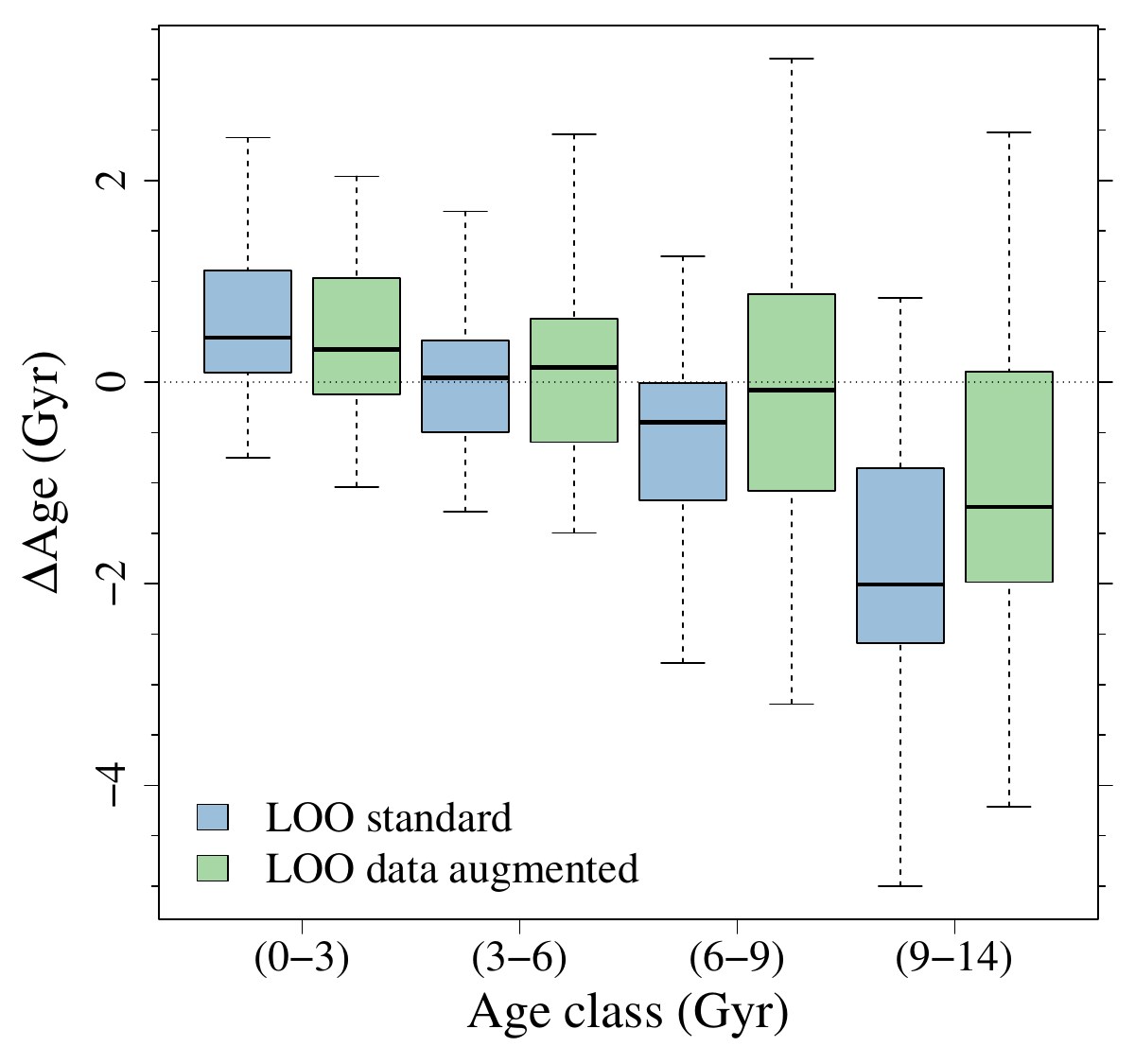}}
        \caption{Comparison of LOO age residuals as a function of asteroseismic age bins. The boxplots illustrate the distribution of errors for each age class. Standard and data augmented models correspond to blue and green boxes, respectively. 
    }
        \label{fig:augmented}
\end{figure}

We therefore tested whether data augmentation could significantly improve model performance. 
To this end, we expanded the original sample using a stratified bootstrap procedure: stars were resampled within 2 Gyr age bins to match the size of the most populated bin, ensuring equal representation across all age groups \citep{Davison1997, Branco2016}
The model was then refitted using this augmented dataset. Importantly, the performance of augmented models must be evaluated solely on original, unseen data. In Fig.~\ref{fig:augmented}, we compare the age residuals from the LOO process -- where each star is excluded along with all its bootstrapped replicates -- against the baseline model. While the augmented model reduces, but does not fully eliminate, the underestimation in the oldest age classes, it also introduces increased variance in the intermediate bins. Consequently, the overall median absolute relative error increased from 19\% in the original model to 22\% in the augmented version.
Therefore, we concluded that the marginal reduction in the age bias trend seen in Fig.~\ref{fig:augmented} did not justify the use of a resampled dataset, especially given the increased overall variance. A larger, more balanced sample would be essential to further refine the model and eliminate the remaining residual trends.

\section{Model availability}\label{sec:appweb}

The statistical model developed in this work is publicly available as a Shiny application \citep{shiny}. Utilizing the \texttt{shinylive} framework \citep{shinylive}, the app is hosted online at \url{https://astro.df.unipi.it/stellar-models/agemachine/}. 

The user interface enables users to upload datasets and provides real-time validation to ensure all required observational parameters are present. For the baseline model, the required predictors are extinction-corrected absolute $G$, $BP$, and $RP$ magnitudes and GSP-Phot [M/H]; users starting from apparent \textit{Gaia} photometry must therefore perform the distance and extinction preprocessing described in Sect.~2.1, or an equivalent correction, before applying the predictor. The application then executes the Bayesian hierarchical model described in this paper to calculate estimated ages and their associated central 68\% predictive intervals. The application verifies that the provided \textit{Gaia} absolute magnitudes fall within the training range of the model. Observations outside this range are excluded from the analysis and flagged as \texttt{NA} in the output.
Finally, results can be exported as local comma-separated values files.

\end{document}